\documentclass[10pt,journal,onecolumn,oneside,letterpaper]{IEEEtran}
\usepackage[T1]{fontenc}
\usepackage{lmodern}
\usepackage{amsmath,amssymb,mathtools,amsthm}
\usepackage{booktabs,microtype,cite,graphicx,tikz}
\usetikzlibrary{arrows.meta,calc,positioning,patterns}
\usepackage[hidelinks,bookmarksnumbered]{hyperref}
\usepackage{bookmark}
\usepackage[figure]{hypcap}
\hypersetup{
  pdftitle={An Exact Universal Noisy-Interference Region in Reduced Parameters for the Two-User Gaussian Interference Channel},
  pdfauthor={Shuo Tan and Syed A. Jafar},
  pdfsubject={Sum capacity of the real two-user Gaussian interference channel},
  pdfkeywords={Gaussian interference channel, sum capacity, treating interference as noise}}
\definecolor{ink}{HTML}{243F58}
\definecolor{tealblue}{HTML}{006967}
\definecolor{copper}{HTML}{A44519}
\newtheorem{theorem}{Theorem}

\newtheorem{lemma}{Lemma}
\newcommand{\E}{\mathbb E}
\newcommand{\X}{\overline X}
\newcommand{\Y}{\overline Y}
\newcommand{\V}{\overline V}
\newcommand{\RT}{R_{\mathrm{TIN}}}
\newcommand{\RD}{R_{\mathrm{TD}}}
\newcommand{\ev}[1]{\eta_{V_{#1}}}
\newcommand{\ey}[2]{\eta_{Y_{#1}}(X_{#2})}
\newcommand{\cyk}{C_{Y,k}}
\newcommand{\cvk}{C_{V,k}}
\newcommand{\rhoV}{\rho_V}
\newcommand{\rhoY}{\rho_Y}
\newcommand{\half}{\tfrac12}
\newcommand{\given}{\mid}

\definecolor{classicfill}{HTML}{278479}
\definecolor{fixedfill}{HTML}{9AD7C7}
\definecolor{gapfill}{HTML}{E9EDF0}
\definecolor{mixfill}{HTML}{F9E2B4}
\definecolor{tdfill}{HTML}{F5C0A9}
\definecolor{classicline}{HTML}{15594F}
\definecolor{fixedline}{HTML}{277464}
\definecolor{diskline}{HTML}{254766}
\definecolor{mixline}{HTML}{986619}
\definecolor{tdline}{HTML}{A44627}

\begin{document}
\title{An Exact Universal Noisy-Interference Region in Reduced Parameters for the Two-User Gaussian Interference Channel}
\author{Shuo~Tan,~\IEEEmembership{Graduate Student Member,~IEEE,}
and Syed~A.~Jafar,~\IEEEmembership{Fellow,~IEEE}\\
{\normalsize Nhu Department of Electrical Engineering and Computer Science, University of California, Irvine, CA 92697, USA}\\
{\normalsize Email: shuot8@uci.edu, syed@uci.edu}}
\maketitle

\begin{abstract}
The  two-user Gaussian interference channel is described by the input output relationship $Y_i=X_i+h_{ij}X_j+Z_i$, $(i,j)\in\{(1,2),(2,1)\}$, where $Z_1,Z_2$ represent independent standard Gaussian noise and the inputs $X_1,X_2$ are subject to transmit power constraints $P_1,P_2$, respectively. Defining \(u_i = |h_{ji}|B_i\) and  \(B_i=1+h_{ij}^2P_j\), it is known that if \(u_1+u_2\le1\) then treating interference as noise with independent
full-power Gaussian codebooks (in short, TIN) achieves sum capacity. Focusing on the reduced parameters $(u_1,u_2)$, we prove that TIN achieves sum capacity
on every channel with the prescribed pair \((u_1,u_2)\) if and only if \(u_1^2+u_2^2\le1\).  For arbitrary channel parameters, the converse yields a larger sufficient
region for optimality of TIN, given by \(u_1^2/B_1+u_2^2\le1\) and \(u_1^2+u_2^2/B_2\le1\). Unlike the conventional approach of bounding the capacity of genie-aided channels, the converse here seeks to directly bound the sum-rate of the original channel. This involves bounding the difference of two key entropies. For this the converse traverses an incremental path from one entropy to the other, introducing auxiliaries along the way to account for entropy changes in a manner analogous to complementary counting. 
\end{abstract}

\section{Introduction}\label{sec:intro}
We consider the  two-user Gaussian interference channel specified by four parameters $(P_1,P_2,h_{12},h_{21})\in\mathbb{R}_{>0}^2\times \mathbb{R}^2$. The channel comprises two transmitters (Tx-1, Tx-2) and two receivers (Rx-1, Rx-2), and the goal of the communication is to send two independent desired messages, \(W_i\sim\operatorname{Unif}(\mathcal W_i)\), from Tx-$i$ to Rx-$i$, for $i\in\{1,2\}$. The channel from the transmitters to the receivers is described by the input-output relationship,
\begin{equation}\label{eq:intro-channel}
 Y_1=X_1+h_{12}X_2+Z_1,\qquad
 Y_2=X_2+h_{21}X_1+Z_2.
\end{equation}
For coding schemes utilizing $n$ channel uses, $X_1,X_2,Y_1,Y_2,Z_1,Z_2$  represent length-$n$ row vectors. Scalars $h_{ij}$ represent the fixed channel coefficient from Tx-\(j\) to Rx-\(i\). The inputs (codewords) $X_1,X_2$ from Tx-$1$, Tx-$2$ respectively, are subject to transmit power constraints 
\(n^{-1}\E\|X_i\|^2\le P_i\). Tx-$i$ encodes \(W_i\) into \(X_i\in\mathbb R^n\), and Rx-\(i\) forms an estimate \(\widehat W_i\) from \(Y_i\).
Without loss of generality the encoding is assumed deterministic, so that $X_1,X_2$ are independent. The rate is \(R_i=n^{-1}\log|\mathcal W_i|\). We will assume natural log throughout, so the rates are expressed in nats per channel use. The capacity region is defined in the standard Shannon theoretic sense under vanishing average error. We focus especially on the sum-rate capacity, \(C_\Sigma\). 

It will be convenient to define \emph{disturbances} $V_1, V_2$ at Rx-$1$ and Rx-$2$, along with their corresponding maximum strength levels $B_1,B_2$ respectively, as
\begin{align}
V_1 &= h_{12}X_2+Z_1,&& B_1=1+h_{12}^2P_2\\
V_2&=h_{21}X_1+Z_2,&& B_2=1+h_{21}^2P_1
\end{align}
so that $Y_1=X_1+V_1$ and $Y_2=X_2+V_2$. 

In particular we are interested in the coding scheme utilizing independent full-power Gaussian codebooks and single-user decoding, referred to as Gaussian treating interference as noise (in short, TIN), which achieves the sum-rate
\begin{equation}\label{eq:intro-sum-rate}
 \RT=\half\log(1+P_1/B_1)+\half\log(1+P_2/B_2).
\end{equation}
We study the question of optimality of TIN for achieving the sum-rate capacity $C_\Sigma$.

In a series of breakthroughs around 2009, Shang, Kramer, and Chen~\cite{skc}, Motahari and Khandani~\cite{mk},
and Annapureddy and Veeravalli~\cite{av} independently showed that
\(\RT\) equals the sum capacity \(C_\Sigma\) when
\begin{equation}\label{eq:triangle}
 \underbrace{|h_{21}|B_1}_{u_1}+\underbrace{|h_{12}|B_2}_{u_2}\le1.
\end{equation}
Remarkably, while the channel has four parameters \((P_1,P_2,h_{12},h_{21})\), this test uses only \(u_1\) and \(u_2\). We call $u_1,u_2$ the \emph{reduced parameters}. Note that different $(P_1,P_2,h_{12},h_{21})$ can give the same reduced pair $(u_1,u_2)$. We will call all such channels \emph{compatible} with $(u_1,u_2)$.

While  much more general explicit conditions have been found for \emph{approximate} optimality of TIN \cite{etw, geng}, the condition \eqref{eq:triangle}, i.e., $u_1+u_2\leq 1$, which we will call the \emph{triangle condition} because it identifies a triangle in $\mathbb{R}_2^+$ in terms of the reduced parameters $u_1,u_2$, represents to the best of our  knowledge the largest parameter regime established thus far for the \emph{exact} optimality of TIN, i.e.,  for the equality $C_\Sigma=\RT$. In this work, by optimality of TIN we refer only to the exact optimality.

Motivated by the dependence of the triangle condition \eqref{eq:triangle} on only the parameters $(u_1,u_2)$, our starting point is the question: \emph{What is the largest set of \((u_1,u_2)\) values for which TIN is optimal on \underline{every} compatible channel?} The hope in posing this `\emph{universal optimality}' question is that a reduced parameter space should make the problem more tractable, and since $u_1,u_2$ seem to be particularly relevant to the optimality of TIN (as evident from the triangle condition), if we are going to look through a narrow lens for the sake of tractability, then the $(u_1,u_2)$ lens could be particularly insightful. As it turns out, the hope is validated in this case by the results of this work, which we outline next.

\subsubsection{A Necessary and Sufficient Condition for Universal Optimality}
As the answer to the universal optimality question, we find (Theorem \ref{th:disk} in Section \ref{sec:results}) that TIN is optimal on every channel with the specified \((u_1,u_2)\) parameters \emph{if and only if}
\begin{align}\label{eq:quarterdisk}
u_1^2+u_2^2\le1.
\end{align}
\begin{figure}[h]
\begin{center}
\begin{tikzpicture}[x=3.1cm,y=3.1cm,>=Stealth,font=\footnotesize]
 \fill[fixedfill] (0,0)--(1,0) arc (0:90:1)--cycle;
 \fill[classicfill] (0,0)--(1,0)--(0,1)--cycle;
 \draw[classicline,semithick] (0,1)--(1,0);
 \draw[diskline,semithick,dashed] (1,0) arc (0:90:1);
 \draw[->] (0,0)--(1.12,0) node[right] {$u_1$};
 \draw[->] (0,0)--(0,1.14) node[above] {$u_2$};
 \node[below] at (1,0) {$1$};
 \node[left] at (0,1) {$1$};
 \node[below left] at (0,0) {$0$};
\end{tikzpicture}
\end{center}\caption{The triangle condition $(u_1+u_2\leq 1)$ and its extension to the quarter-disk condition $(u_1^2+u_2^2\leq 1)$ are illustrated in the reduced parameter space $(u_1,u_2)$, where $u_1=|h_{21}|(1+h_{12}^2P_2)$ and $u_2=|h_{12}|(1+h_{21}^2P_1)$.}\label{fig:quarterdisk}
\end{figure}
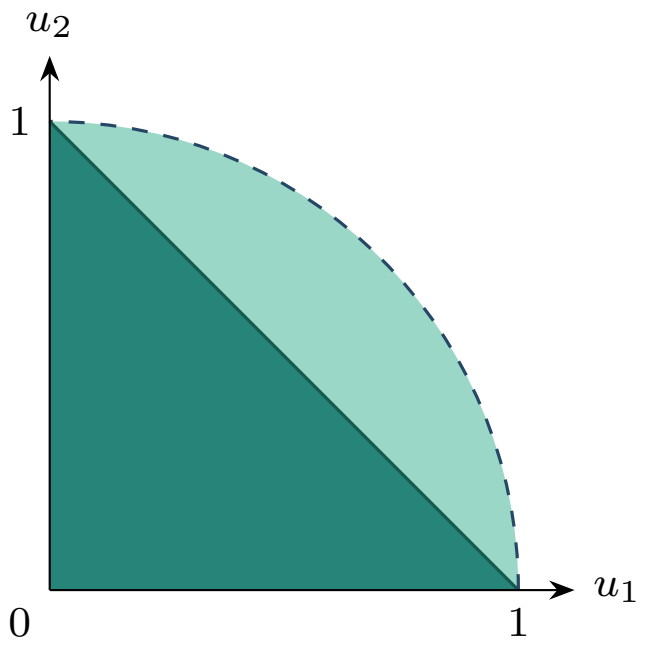

Let us call \eqref{eq:quarterdisk} the \emph{quarter-disk} condition, as it represents the shaded quarter disk illustrated in Fig. \ref{fig:quarterdisk}, extending the triangle condition which is also illustrated in the same figure. Let us note that unlike the triangle condition, the quarter-disk condition is an \emph{if and only if} condition, in the sense that 1) TIN is optimal for every channel that has its $(u_1,u_2)$ parameters in the quarter disk, and 2) for any $(u_1,u_2)$ outside the quarter disk there exist compatible channels for which TIN is strictly suboptimal. Note however, that this does not imply that TIN is strictly suboptimal for \emph{every} compatible channel outside the quarter disk. 

\subsubsection{A Broader Sufficient Condition for Optimality of TIN}
The converse bound that led to the quarter disk condition generalizes to show (Theorem \ref{th:fixed} in Section \ref{sec:results}) that \(C_\Sigma=\RT\) whenever
\begin{equation}\label{eq:intro-fixed}
 \frac{u_1^2}{B_1}+u_2^2\le1,\qquad
 u_1^2+\frac{u_2^2}{B_2}\le1.
\end{equation}
It is easy to verify (because $B_1,B_2\geq 1$ by definition) that this condition holds throughout the quarter disk in the $(u_1,u_2)$ space, but more importantly, it also applies to some $(P_1,P_2,h_{12},h_{21})$ channels whose  $(u_1,u_2)$ parameters fall outside the quarter disk, thereby establishing the optimality of TIN for those channels.

\begin{figure}[!ht]
\centering
\begingroup
\definecolor{classicfill}{HTML}{278479}
\definecolor{diskfill}{HTML}{70B9A4}
\definecolor{fixedfill}{HTML}{9AD7C7}
\definecolor{gapfill}{HTML}{E9EDF0}
\definecolor{mixfill}{HTML}{F9E2B4}
\definecolor{tdfill}{HTML}{F5C0A9}
\definecolor{classicline}{HTML}{15594F}
\definecolor{fixedline}{HTML}{277464}
\definecolor{diskline}{HTML}{254766}
\definecolor{mixline}{HTML}{986619}
\definecolor{tdline}{HTML}{A44627}
\def\tinClassic{%
(0.49875928,-2.000000) (0.49865379,-1.964286) (0.49853941,-1.928571) (0.49841541,-1.892857) (0.49828098,-1.857143)%
(0.49813528,-1.821429) (0.49797738,-1.785714) (0.49780628,-1.750000) (0.49762091,-1.714286) (0.49742013,-1.678571)%
(0.49720267,-1.642857) (0.49696722,-1.607143) (0.49671234,-1.571429) (0.49643650,-1.535714) (0.49613804,-1.500000)%
(0.49581521,-1.464286) (0.49546612,-1.428571) (0.49508875,-1.392857) (0.49468097,-1.357143) (0.49424048,-1.321429)%
(0.49376486,-1.285714) (0.49325153,-1.250000) (0.49269776,-1.214286) (0.49210067,-1.178571) (0.49145721,-1.142857)%
(0.49076417,-1.107143) (0.49001822,-1.071429) (0.48921582,-1.035714) (0.48835331,-1.000000) (0.48742689,-0.964286)%
(0.48643260,-0.928571) (0.48536638,-0.892857) (0.48422403,-0.857143) (0.48300128,-0.821429) (0.48169377,-0.785714)%
(0.48029711,-0.750000) (0.47880686,-0.714286) (0.47721859,-0.678571) (0.47552792,-0.642857) (0.47373053,-0.607143)%
(0.47182223,-0.571429) (0.46979896,-0.535714) (0.46765688,-0.500000) (0.46539236,-0.464286) (0.46300207,-0.428571)%
(0.46048302,-0.392857) (0.45783257,-0.357143) (0.45504848,-0.321429) (0.45212897,-0.285714) (0.44907276,-0.250000)%
(0.44587904,-0.214286) (0.44254757,-0.178571) (0.43907862,-0.142857) (0.43547306,-0.107143) (0.43173232,-0.071429)%
(0.42785839,-0.035714) (0.42385380,0.000000) (0.41972165,0.035714) (0.41546556,0.071429) (0.41108963,0.107143)%
(0.40659842,0.142857) (0.40199694,0.178571) (0.39729055,0.214286) (0.39248498,0.250000) (0.38758626,0.285714)%
(0.38260065,0.321429) (0.37753464,0.357143) (0.37239486,0.392857) (0.36718807,0.428571) (0.36192108,0.464286)%
(0.35660077,0.500000) (0.35123396,0.535714) (0.34582746,0.571429) (0.34038799,0.607143) (0.33492216,0.642857)%
(0.32943643,0.678571) (0.32393711,0.714286) (0.31843033,0.750000) (0.31292202,0.785714) (0.30741788,0.821429)%
(0.30192340,0.857143) (0.29644381,0.892857) (0.29098412,0.928571) (0.28554907,0.964286) (0.28014315,1.000000)%
(0.27477060,1.035714) (0.26943541,1.071429) (0.26414132,1.107143) (0.25889179,1.142857) (0.25369008,1.178571)%
(0.24853918,1.214286) (0.24344186,1.250000) (0.23840066,1.285714) (0.23341789,1.321429) (0.22849567,1.357143)%
(0.22363589,1.392857) (0.21884027,1.428571) (0.21411032,1.464286) (0.20944738,1.500000) (0.20485263,1.535714)%
(0.20032707,1.571429) (0.19587156,1.607143) (0.19148681,1.642857) (0.18717338,1.678571) (0.18293172,1.714286)%
(0.17876215,1.750000) (0.17466487,1.785714) (0.17063997,1.821429) (0.16668746,1.857143) (0.16280724,1.892857)%
(0.15899911,1.928571) (0.15526282,1.964286) (0.15159802,2.000000) (0.14800431,2.035714) (0.14448120,2.071429)%
(0.14102816,2.107143) (0.13764461,2.142857) (0.13432990,2.178571) (0.13108335,2.214286) (0.12790423,2.250000)%
(0.12479179,2.285714) (0.12174523,2.321429) (0.11876372,2.357143) (0.11584641,2.392857) (0.11299243,2.428571)%
(0.11020088,2.464286) (0.10747084,2.500000) (0.10480139,2.535714) (0.10219158,2.571429) (0.09964047,2.607143)%
(0.09714709,2.642857) (0.09471047,2.678571) (0.09232964,2.714286) (0.09000363,2.750000) (0.08773145,2.785714)%
(0.08551213,2.821429) (0.08334471,2.857143) (0.08122819,2.892857) (0.07916161,2.928571) (0.07714402,2.964286)%
(0.07517444,3.000000)%
}
\def\tinDisk{%
(0.70362324,-2.000000) (0.70332940,-1.964286) (0.70301120,-1.928571) (0.70266670,-1.892857) (0.70229381,-1.857143)%
(0.70189028,-1.821429) (0.70145373,-1.785714) (0.70098159,-1.750000) (0.70047111,-1.714286) (0.69991937,-1.678571)%
(0.69932325,-1.642857) (0.69867943,-1.607143) (0.69798439,-1.571429) (0.69723440,-1.535714) (0.69642548,-1.500000)%
(0.69555349,-1.464286) (0.69461400,-1.428571) (0.69360240,-1.392857) (0.69251385,-1.357143) (0.69134328,-1.321429)%
(0.69008542,-1.285714) (0.68873480,-1.250000) (0.68728575,-1.214286) (0.68573244,-1.178571) (0.68406891,-1.142857)%
(0.68228904,-1.107143) (0.68038664,-1.071429) (0.67835547,-1.035714) (0.67618925,-1.000000) (0.67388175,-0.964286)%
(0.67142680,-0.928571) (0.66881836,-0.892857) (0.66605058,-0.857143) (0.66311784,-0.821429) (0.66001482,-0.785714)%
(0.65673659,-0.750000) (0.65327861,-0.714286) (0.64963687,-0.678571) (0.64580786,-0.642857) (0.64178871,-0.607143)%
(0.63757718,-0.571429) (0.63317174,-0.535714) (0.62857160,-0.500000) (0.62377671,-0.464286) (0.61878784,-0.428571)%
(0.61360653,-0.392857) (0.60823515,-0.357143) (0.60267686,-0.321429) (0.59693558,-0.285714) (0.59101600,-0.250000)%
(0.58492355,-0.214286) (0.57866431,-0.178571) (0.57224500,-0.142857) (0.56567294,-0.107143) (0.55895593,-0.071429)%
(0.55210227,-0.035714) (0.54512064,0.000000) (0.53802002,0.035714) (0.53080970,0.071429) (0.52349914,0.107143)%
(0.51609793,0.142857) (0.50861576,0.178571) (0.50106232,0.214286) (0.49344727,0.250000) (0.48578017,0.285714)%
(0.47807047,0.321429) (0.47032744,0.357143) (0.46256013,0.392857) (0.45477735,0.428571) (0.44698765,0.464286)%
(0.43919928,0.500000) (0.43142018,0.535714) (0.42365795,0.571429) (0.41591987,0.607143) (0.40821284,0.642857)%
(0.40054342,0.678571) (0.39291783,0.714286) (0.38534189,0.750000) (0.37782109,0.785714) (0.37036055,0.821429)%
(0.36296506,0.857143) (0.35563905,0.892857) (0.34838661,0.928571) (0.34121152,0.964286) (0.33411724,1.000000)%
(0.32710691,1.035714) (0.32018339,1.071429) (0.31334926,1.107143) (0.30660680,1.142857) (0.29995807,1.178571)%
(0.29340484,1.214286) (0.28694869,1.250000) (0.28059093,1.285714) (0.27433269,1.321429) (0.26817488,1.357143)%
(0.26211823,1.392857) (0.25616329,1.428571) (0.25031044,1.464286) (0.24455990,1.500000) (0.23891175,1.535714)%
(0.23336592,1.571429) (0.22792221,1.607143) (0.22258033,1.642857) (0.21733984,1.678571) (0.21220022,1.714286)%
(0.20716085,1.750000) (0.20222101,1.785714) (0.19737993,1.821429) (0.19263672,1.857143) (0.18799047,1.892857)%
(0.18344019,1.928571) (0.17898481,1.964286) (0.17462325,2.000000) (0.17035436,2.035714) (0.16617695,2.071429)%
(0.16208981,2.107143) (0.15809169,2.142857) (0.15418131,2.178571) (0.15035736,2.214286) (0.14661852,2.250000)%
(0.14296346,2.285714) (0.13939082,2.321429) (0.13589924,2.357143) (0.13248734,2.392857) (0.12915376,2.428571)%
(0.12589710,2.464286) (0.12271598,2.500000) (0.11960903,2.535714) (0.11657487,2.571429) (0.11361212,2.607143)%
(0.11071941,2.642857) (0.10789539,2.678571) (0.10513870,2.714286) (0.10244799,2.750000) (0.09982195,2.785714)%
(0.09725925,2.821429) (0.09475858,2.857143) (0.09231865,2.892857) (0.08993819,2.928571) (0.08761593,2.964286)%
(0.08535062,3.000000)%
}
\def\tinFixed{%
(0.70448506,-2.000000) (0.70426308,-1.964286) (0.70402257,-1.928571) (0.70376200,-1.892857) (0.70347977,-1.857143)%
(0.70317412,-1.821429) (0.70284318,-1.785714) (0.70248495,-1.750000) (0.70209726,-1.714286) (0.70167781,-1.678571)%
(0.70122412,-1.642857) (0.70073355,-1.607143) (0.70020328,-1.571429) (0.69963030,-1.535714) (0.69901140,-1.500000)%
(0.69834317,-1.464286) (0.69762202,-1.428571) (0.69684411,-1.392857) (0.69600540,-1.357143) (0.69510164,-1.321429)%
(0.69412833,-1.285714) (0.69308079,-1.250000) (0.69195410,-1.214286) (0.69074313,-1.178571) (0.68944256,-1.142857)%
(0.68804688,-1.107143) (0.68655039,-1.071429) (0.68494726,-1.035714) (0.68323153,-1.000000) (0.68139711,-0.964286)%
(0.67943788,-0.928571) (0.67734766,-0.892857) (0.67512030,-0.857143) (0.67274970,-0.821429) (0.67022986,-0.785714)%
(0.66755495,-0.750000) (0.66471935,-0.714286) (0.66171772,-0.678571) (0.65854504,-0.642857) (0.65519671,-0.607143)%
(0.65166857,-0.571429) (0.64795697,-0.535714) (0.64405884,-0.500000) (0.63997172,-0.464286) (0.63569382,-0.428571)%
(0.63122406,-0.392857) (0.62656208,-0.357143) (0.62170829,-0.321429) (0.61666388,-0.285714) (0.61143081,-0.250000)%
(0.60601182,-0.214286) (0.60041042,-0.178571) (0.59463086,-0.142857) (0.58867812,-0.107143) (0.58255782,-0.071429)%
(0.57627626,-0.035714) (0.56984029,0.000000) (0.56325730,0.035714) (0.55653515,0.071429) (0.54968212,0.107143)%
(0.54270681,0.142857) (0.53561814,0.178571) (0.52842522,0.214286) (0.52113733,0.250000) (0.51376387,0.285714)%
(0.50631427,0.321429) (0.49879794,0.357143) (0.49122425,0.392857) (0.48360248,0.428571) (0.47594172,0.464286)%
(0.46825093,0.500000) (0.46053882,0.535714) (0.45281387,0.571429) (0.44508430,0.607143) (0.43735802,0.642857)%
(0.42964266,0.678571) (0.42194550,0.714286) (0.41427352,0.750000) (0.40663334,0.785714) (0.39903126,0.821429)%
(0.39147321,0.857143) (0.38396479,0.892857) (0.37651127,0.928571) (0.36911756,0.964286) (0.36178824,1.000000)%
(0.35452758,1.035714) (0.34733952,1.071429) (0.34022768,1.107143) (0.33319539,1.142857) (0.32624570,1.178571)%
(0.31938136,1.214286) (0.31260485,1.250000) (0.30591841,1.285714) (0.29932401,1.321429) (0.29282340,1.357143)%
(0.28641810,1.392857) (0.28010940,1.428571) (0.27389841,1.464286) (0.26778604,1.500000) (0.26177301,1.535714)%
(0.25585987,1.571429) (0.25004701,1.607143) (0.24433468,1.642857) (0.23872296,1.678571) (0.23321183,1.714286)%
(0.22780112,1.750000) (0.22249054,1.785714) (0.21727973,1.821429) (0.21216817,1.857143) (0.20715531,1.892857)%
(0.20224046,1.928571) (0.19742289,1.964286) (0.19270178,2.000000) (0.18807624,2.035714) (0.18354533,2.071429)%
(0.17910804,2.107143) (0.17476333,2.142857) (0.17051010,2.178571) (0.16634721,2.214286) (0.16227349,2.250000)%
(0.15828773,2.285714) (0.15438870,2.321429) (0.15057515,2.357143) (0.14684580,2.392857) (0.14319934,2.428571)%
(0.13963447,2.464286) (0.13614987,2.500000) (0.13274420,2.535714) (0.12941612,2.571429) (0.12616430,2.607143)%
(0.12298738,2.642857) (0.11988402,2.678571) (0.11685288,2.714286) (0.11389261,2.750000) (0.11100188,2.785714)%
(0.10817935,2.821429) (0.10542371,2.857143) (0.10273364,2.892857) (0.10010783,2.928571) (0.09754499,2.964286)%
(0.09504385,3.000000)%
}
\def\tinTD{%
(0.70535430,-2.000000) (0.70520550,-1.964286) (0.70504419,-1.928571) (0.70486935,-1.892857) (0.70467986,-1.857143)%
(0.70447453,-1.821429) (0.70425208,-1.785714) (0.70401111,-1.750000) (0.70375014,-1.714286) (0.70346756,-1.678571)%
(0.70316165,-1.642857) (0.70283056,-1.607143) (0.70247232,-1.571429) (0.70208481,-1.535714) (0.70166576,-1.500000)%
(0.70121275,-1.464286) (0.70072320,-1.428571) (0.70019436,-1.392857) (0.69962330,-1.357143) (0.69900693,-1.321429)%
(0.69834196,-1.285714) (0.69762490,-1.250000) (0.69685210,-1.214286) (0.69601968,-1.178571) (0.69512361,-1.142857)%
(0.69415964,-1.107143) (0.69312334,-1.071429) (0.69201010,-1.035714) (0.69081515,-1.000000) (0.68953356,-0.964286)%
(0.68816026,-0.928571) (0.68669004,-0.892857) (0.68511763,-0.857143) (0.68343766,-0.821429) (0.68164472,-0.785714)%
(0.67973342,-0.750000) (0.67769838,-0.714286) (0.67553430,-0.678571) (0.67323600,-0.642857) (0.67079847,-0.607143)%
(0.66821692,-0.571429) (0.66548683,-0.535714) (0.66260398,-0.500000) (0.65956456,-0.464286) (0.65636515,-0.428571)%
(0.65300281,-0.392857) (0.64947511,-0.357143) (0.64578019,-0.321429) (0.64191677,-0.285714) (0.63788417,-0.250000)%
(0.63368239,-0.214286) (0.62931205,-0.178571) (0.62477445,-0.142857) (0.62007155,-0.107143) (0.61520596,-0.071429)%
(0.61018093,-0.035714) (0.60500033,0.000000) (0.59966861,0.035714) (0.59419076,0.071429) (0.58857230,0.107143)%
(0.58281920,0.142857) (0.57693783,0.178571) (0.57093496,0.214286) (0.56481765,0.250000) (0.55859321,0.285714)%
(0.55226919,0.321429) (0.54585325,0.357143) (0.53935319,0.392857) (0.53277686,0.428571) (0.52613212,0.464286)%
(0.51942680,0.500000) (0.51266865,0.535714) (0.50586533,0.571429) (0.49902438,0.607143) (0.49215313,0.642857)%
(0.48525876,0.678571) (0.47834823,0.714286) (0.47142827,0.750000) (0.46450536,0.785714) (0.45758573,0.821429)%
(0.45067535,0.857143) (0.44377992,0.892857) (0.43690485,0.928571) (0.43005528,0.964286) (0.42323609,1.000000)%
(0.41645184,1.035714) (0.40970687,1.071429) (0.40300520,1.107143) (0.39635062,1.142857) (0.38974664,1.178571)%
(0.38319654,1.214286) (0.37670332,1.250000) (0.37026977,1.285714) (0.36389845,1.321429) (0.35759170,1.357143)%
(0.35135162,1.392857) (0.34518016,1.428571) (0.33907902,1.464286) (0.33304976,1.500000) (0.32709375,1.535714)%
(0.32121217,1.571429) (0.31540608,1.607143) (0.30967637,1.642857) (0.30402379,1.678571) (0.29844896,1.714286)%
(0.29295236,1.750000) (0.28753437,1.785714) (0.28219526,1.821429) (0.27693518,1.857143) (0.27175419,1.892857)%
(0.26665227,1.928571) (0.26162930,1.964286) (0.25668509,2.000000) (0.25181937,2.035714) (0.24703181,2.071429)%
(0.24232201,2.107143) (0.23768952,2.142857) (0.23313382,2.178571) (0.22865437,2.214286) (0.22425056,2.250000)%
(0.21992175,2.285714) (0.21566726,2.321429) (0.21148637,2.357143) (0.20737834,2.392857) (0.20334240,2.428571)%
(0.19937774,2.464286) (0.19548356,2.500000) (0.19165900,2.535714) (0.18790323,2.571429) (0.18421536,2.607143)%
(0.18059451,2.642857) (0.17703980,2.678571) (0.17355030,2.714286) (0.17012513,2.750000) (0.16676335,2.785714)%
(0.16346406,2.821429) (0.16022632,2.857143) (0.15704922,2.892857) (0.15393183,2.928571) (0.15087322,2.964286)%
(0.14787248,3.000000)%
}
\def\tinMix{%
(0.70535322,-2.000000) (0.70520423,-1.964286) (0.70504269,-1.928571) (0.70486758,-1.892857) (0.70467779,-1.857143)%
(0.70447209,-1.821429) (0.70424921,-1.785714) (0.70400774,-1.750000) (0.70374617,-1.714286) (0.70346290,-1.678571)%
(0.70315617,-1.642857) (0.70282414,-1.607143) (0.70246478,-1.571429) (0.70207596,-1.535714) (0.70165538,-1.500000)%
(0.70120057,-1.464286) (0.70070892,-1.428571) (0.70017763,-1.392857) (0.69960371,-1.357143) (0.69898400,-1.321429)%
(0.69831513,-1.285714) (0.69759354,-1.250000) (0.69681545,-1.214286) (0.69597690,-1.178571) (0.69507369,-1.142857)%
(0.69410144,-1.107143) (0.69305555,-1.071429) (0.69193122,-1.035714) (0.69072344,-1.000000) (0.68942704,-0.964286)%
(0.68803667,-0.928571) (0.68654683,-0.892857) (0.68495187,-0.857143) (0.68324605,-0.821429) (0.68142354,-0.785714)%
(0.67947847,-0.750000) (0.67740494,-0.714286) (0.67519709,-0.678571) (0.67284914,-0.642857) (0.67035543,-0.607143)%
(0.66771045,-0.571429) (0.66490893,-0.535714) (0.66194587,-0.500000) (0.65881662,-0.464286) (0.65551689,-0.428571)%
(0.65204286,-0.392857) (0.64839116,-0.357143) (0.64455899,-0.321429) (0.64054413,-0.285714) (0.63634498,-0.250000)%
(0.63196059,-0.214286) (0.62739070,-0.178571) (0.62263572,-0.142857) (0.61769681,-0.107143) (0.61257581,-0.071429)%
(0.60727530,-0.035714) (0.60179853,0.000000) (0.59614943,0.035714) (0.59033258,0.071429) (0.58435319,0.107143)%
(0.57821703,0.142857) (0.57193040,0.178571) (0.56550009,0.214286) (0.55893332,0.250000) (0.55223771,0.285714)%
(0.54542119,0.321429) (0.53849195,0.357143) (0.53145842,0.392857) (0.52432919,0.428571) (0.51711296,0.464286)%
(0.50981849,0.500000) (0.50245458,0.535714) (0.49502997,0.571429) (0.48755335,0.607143) (0.48003332,0.642857)%
(0.47247831,0.678571) (0.46489660,0.714286) (0.45729628,0.750000) (0.44968520,0.785714) (0.44207099,0.821429)%
(0.43446100,0.857143) (0.42686232,0.892857) (0.41928176,0.928571) (0.41172583,0.964286) (0.40420075,1.000000)%
(0.39671241,1.035714) (0.38926642,1.071429) (0.38186808,1.107143) (0.37452237,1.142857) (0.36723397,1.178571)%
(0.36000727,1.214286) (0.35284636,1.250000) (0.34575504,1.285714) (0.33873682,1.321429) (0.33179494,1.357143)%
(0.32493239,1.392857) (0.31815187,1.428571) (0.31145586,1.464286) (0.30484657,1.500000) (0.29832601,1.535714)%
(0.29189593,1.571429) (0.28555791,1.607143) (0.27931329,1.642857) (0.27316323,1.678571) (0.26710872,1.714286)%
(0.26115056,1.750000) (0.25528937,1.785714) (0.24952565,1.821429) (0.24385971,1.857143) (0.23829175,1.892857)%
(0.23282184,1.928571) (0.22744989,1.964286) (0.22217574,2.000000) (0.21699910,2.035714) (0.21191957,2.071429)%
(0.20693667,2.107143) (0.20204983,2.142857) (0.19725840,2.178571) (0.19256165,2.214286) (0.18795879,2.250000)%
(0.18344896,2.285714) (0.17903124,2.321429) (0.17470465,2.357143) (0.17046819,2.392857) (0.16632080,2.428571)%
(0.16226136,2.464286) (0.15828875,2.500000) (0.15440181,2.535714) (0.15059933,2.571429) (0.14688010,2.607143)%
(0.14324288,2.642857) (0.13968642,2.678571) (0.13620945,2.714286) (0.13281068,2.750000) (0.12948882,2.785714)%
(0.12624258,2.821429) (0.12307066,2.857143) (0.11997174,2.892857) (0.11694452,2.928571) (0.11398769,2.964286)%
(0.11109996,3.000000)%
}

\begin{minipage}[b]{.69\linewidth}
\centering
\resizebox{\linewidth}{!}{%
\begin{tikzpicture}[x=11.9cm,y=.85cm,font=\small]
 \begin{scope}
  \clip (0,-2) rectangle (.8,3);
  \fill[tdfill] (0,-2) rectangle (.8,3);
  \fill[mixfill] plot coordinates {\tinTD} -- (0,3)--(0,-2)--cycle;
  \path[pattern=north east lines,pattern color=mixline!45]
      plot coordinates {\tinTD} -- (0,3)--(0,-2)--cycle;
  \fill[gapfill] plot coordinates {\tinMix} -- (0,3)--(0,-2)--cycle;
  \fill[fixedfill] plot coordinates {\tinFixed} -- (0,3)--(0,-2)--cycle;
  \fill[diskfill] plot coordinates {\tinDisk} -- (0,3)--(0,-2)--cycle;
  \fill[classicfill] plot coordinates {\tinClassic} -- (0,3)--(0,-2)--cycle;
  \foreach \x in {.1,.2,.3,.4,.5,.6,.7}
   \draw[ink,opacity=.18] (\x,-2)--(\x,3);
  \foreach \y in {-1,0,1,2}
   \draw[ink,opacity=.18] (0,\y)--(.8,\y);
  \draw[classicline,thick] plot coordinates {\tinClassic};
  \draw[diskline,thick,dashed] plot coordinates {\tinDisk};
  \draw[fixedline,thick] plot coordinates {\tinFixed};
  \draw[mixline,thick] plot coordinates {\tinMix};
  \draw[tdline,thick] plot coordinates {\tinTD};
 \end{scope}
 \draw[ink!65] (0,-2) rectangle (.8,3);
 \foreach \x in {0,.1,.2,.3,.4,.5,.6,.7,.8}
   \draw[ink!65] (\x,-2)--++(0,-.08)
     node[below,text=ink] {\pgfmathprintnumber[fixed,precision=1]{\x}};
 \foreach \y/\p in {-2/0.01,-1/0.1,0/1,1/10,2/100,3/1000}
   \draw[ink!65] (0,\y)--++(-.007,0) node[left,text=ink] {\p};
 \node[text=ink] at (.4,-2.78) {Cross-gain magnitude \( |h| \)};
 \node[rotate=90,text=ink] at (-.091,.5) {Per-user power \(P\)};
\end{tikzpicture}}\par
\end{minipage}
\par\smallskip
\newcommand{\tinKey}[2][]{%
  \tikz[baseline=-.55ex]{%
    \fill[#2] (0,0) rectangle (.33,.18);
    \path[draw=ink!65,line width=.35pt,#1] (0,0) rectangle (.33,.18);%
  }\,%
}
{\footnotesize
\renewcommand{\arraystretch}{1.18}%
\begin{tabular}{@{}l@{\hspace{1.2em}}l@{}}
 \tinKey{classicfill} Triangle Region~\cite{skc,mk,av} (Boundary: \(u_1+u_2=1\))
 &\tinKey{gapfill} Gap: Optimality of TIN undetermined\\
 \tinKey{diskfill} Theorem~\ref{th:disk} (Quarter Disk) Region (Dashed boundary: \(u_1^2+u_2^2=1\))
 &\tinKey[pattern=north east lines,pattern color=mixline!45]{mixfill}
  Power-sharing beats TIN~\cite{costa,zp} (Boundary: \(\Delta(P,h)=0\))\\
 \tinKey{fixedfill} Theorem~\ref{th:fixed} Region (Solid boundary: \(h^2B(B+1)=1\))
 &\tinKey{tdfill} Time division beats TIN (Boundary: \(2h^2B=1\))\\
\end{tabular}\par}
\endgroup

\caption{Optimality of TIN conditions in the symmetric channel $(h_{12}=h_{21}=h, P_1=P_2=P)$.
TIN is optimal in the regions shaded in green, and strictly suboptimal in hatched  and orange regions. The gray region represents the gap where optimality of TIN remains undetermined by these conditions. Here \(\Delta(P,h)\triangleq\log\!\big(B^3/(B+P)\big)-1+(1+2P)/[B(B+P)]\).}
\label{fig:disk}
\end{figure}
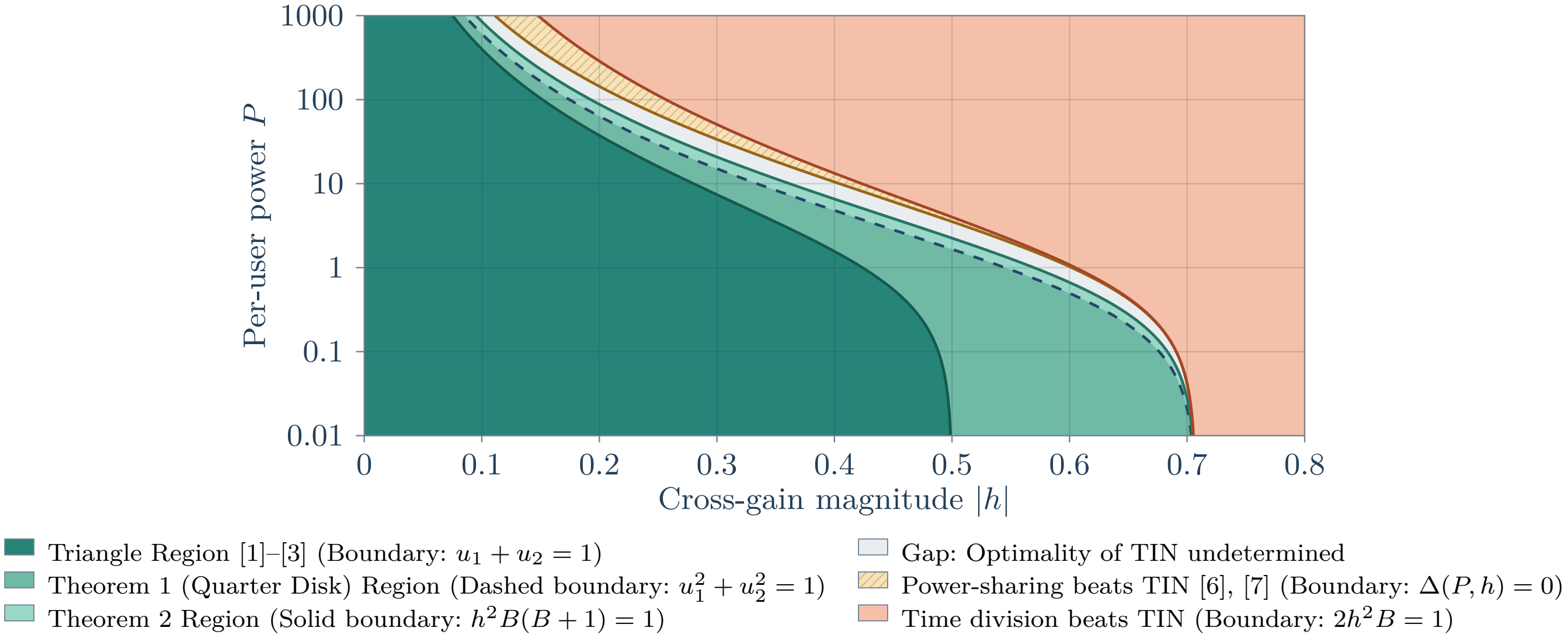

To compare the regions, let us consider the symmetric channel with $P_1=P_2=P$ and $h_{12}=h_{21}=h$, so that we have only two relevant parameters $(P,h)$. For this symmetric setting, Fig.~\ref{fig:disk} shows the triangle bound region in dark green, the quarter-disk region of Theorem \ref{th:disk} in light green with a dashed boundary, and the extended region of Theorem \ref{th:fixed} in lighter green with a solid boundary. In all these regions, TIN is optimal. The figure also shows in orange where time-division beats TIN, and in hatched pattern where a power-sharing (time-sharing of a TIN scheme at reduced power levels and a time-division scheme, the threshold \(\Delta(P,h)=0\) follows from \cite{costa,zp}) scheme beats TIN, so that TIN is strictly suboptimal in both of those regions. The narrow light gray band shows the gap where optimality of TIN remains undetermined by these  conditions.\footnote{As a side remark, it may be noteworthy that AI tools find integral tests \cite{TanJafar2026Beyond} which indicate that the TIN optimality region
can be further expanded, but our pursuit of clean conditions in this work only takes us as far as Theorem 2.}

Let us  highlight a few distinctive aspects of the converse in this work. A common approach in prior TIN-optimality converses~\cite{skc,mk,av,lnx,lnx2015,blny,farsani2014,sckp2010,sckp2011,av2011,sp2013}
is to bound the sum-capacity of a genie-aided channel. By a \emph{genie} here we mean additional information, say $G_1,G_2$ supplied to Rx-1, Rx-2 for free, respectively. The conventional approach then upper bounds $I(X_1;Y_1,G_1)+I(X_2;Y_2,G_2)$. Instead, we seek to directly bound $I(X_1;Y_1)+I(X_2;Y_2)$. In particular, note that
\begin{align}\label{eq:intro-pair}
nR_{\rm TIN}-\sum_{i=1}^2 I(X_i;Y_i)
=[h(\V_2)-h(\Y_1)]+[h(\V_1)-h(\Y_2)],
\end{align}
where $\Y_i=Y_i/\sqrt{P_i+B_i}$ and $\V_i=V_i/\sqrt{B_i}$
are the normalized output and disturbance observations, respectively.
Thus, to establish the optimality of TIN, it suffices to show that
the right-hand side is non-negative.
Intuitively, relative to full-power Gaussian signaling, the loss
in sum-rate due to reduced output entropies must be at least as large
as the gain due to reduced disturbance entropies.
As indicated in \eqref{eq:intro-pair} we pair the output and disturbance observations corresponding to the same transmitter, e.g.,
$\Y_1$ and $\V_2$, as they contain the same codeword $X_1$. 

To facilitate the comparison, say between $h(\Y_1)$ and $h(\V_2)$,
the converse introduces certain \emph{auxiliaries}.
Unlike genies, these auxiliaries are motivated by an idea analogous
to \emph{complementary counting}.
Allowing some simplification for the sake of intuition, auxiliaries
$C_Y,C_V$ constitute a completion of $\Y_1$ and $\V_2$, respectively, to equivalent joint observations, $(\Y_1,C_Y)\equiv(\V_2,C_V)$, so that the desired difference of entropies $h(\Y_1)-h(\V_2)$ can be expressed equivalently as the difference of the conditional entropies of their respective complements, $h(C_V\mid \V_2)-h(C_Y\mid \Y_1)$. Such a use of `auxiliaries' is reminiscent of the auxiliary receiver approach of Gohari and Nair \cite{Gohari_Nair_Auxiliary}, in that both introduce artificial observations to facilitate converse arguments rather than to enhance the original channel. 

Another noteworthy aspect of the converse is that it takes an incremental approach. Instead of comparing $h(\Y_1)$ and $h(\V_2)$ in a single step,
we construct a path between the two observations in an artificially
expanded observation space (with an $m$-fold increase in the number
of dimensions). Traversing the path involves transforming, one row at a time,
the components of $\V_2$ into the corresponding components of $\Y_1$.
At each step along the path, we account for the incremental change
in entropy by introducing auxiliaries and bounding the difference
of their conditional entropies. The intermediate entropies cancel upon summing the entropy differences across the $m$ steps. 
Crucially, while the signal power transfers in each step scale as
$1/m$, the looseness introduced by the entropy bounds in each step
scales as $O(1/m^2)$, so that the cumulative gap
across the $m$ steps vanishes as $m\to\infty$, leading to the
desired converse bound.

\section{Main Results}\label{sec:results}

\begin{theorem}\label{th:disk}
For any \(u_1,u_2\ge0\),
\begin{equation}\label{eq:disk}
 u_1^2+u_2^2\le 1
 \quad\Longleftrightarrow\quad C_\Sigma=\RT\ \text{on every compatible channel}.
\end{equation}
\end{theorem}
\begin{theorem}\label{th:fixed}
Gaussian TIN achieves sum capacity, \(C_\Sigma=\RT\), if
\begin{equation}\label{eq:fixed}
 \frac{u_1^2}{B_1}+u_2^2\le 1,\qquad
 u_1^2+\frac{u_2^2}{B_2}\le 1.
\end{equation}
\end{theorem}
The proof of Theorem~\ref{th:fixed}, provided in Section \ref{sec:proof}, will be our main technical focus.\footnote{If one of the cross-gains is zero, e.g., when \(h_{12}=0\), we have a Gaussian Z channel and it is  known that its sum-capacity equals the TIN rate  when \(|h_{21}|\le1\)~\cite{sason}. If both gains are zero,  TIN trivially achieves sum capacity. Thus, we will assume both cross-gains are non-zero.} Note that Theorem~\ref{th:fixed} implies the sufficient direction of Theorem~\ref{th:disk}. The necessary condition of Theorem~\ref{th:disk} is proved in Appendix~\ref{app:td} by a straightforward time division argument.

For an intuitive understanding, it may be useful to refer to the simplified (loose) one-shot converse bound in Section~\ref{sec:oneshot} after becoming familiar with the notation used in Section \ref{sec:proof}. Otherwise, Section~\ref{sec:oneshot} is redundant. The complete proof in Section \ref{sec:proof} is a bit more involved as it involves $m$ incremental steps,  and applies the limit $m\to\infty$ to obtain the tight bound.

\section{\texorpdfstring{Proof of Theorem~\ref{th:fixed}}{Proof of the fixed-channel theorem}}\label{sec:proof}
We assume both cross-gains are nonzero for the converse proof below.
We first reduce to independent, zero-mean inputs that meet the average
power constraints with equality. Take an original length-\((n-1)\) code
with deterministic encoders and independent messages. Subtract the
mean of each input block and let \(\widetilde X_i\) denote the resulting
length-\((n-1)\) block. The subtraction can only decrease the power.
Append one symbol to \(\widetilde X_i\) by choosing either sign of
\(\sqrt{nP_i-\E\|\widetilde X_i\|^2}\) with equal probability,
independently across users and independently of the original blocks.
The appended symbol has zero mean and second moment
\(nP_i-\E\|\widetilde X_i\|^2\), so the resulting length-\(n\) blocks
\(X_i\) are independent, have zero mean, and satisfy \(\E\|X_i\|^2=nP_i\).
The decoders can ignore the last output symbol and compensate for the
deterministic shifts in the first \(n-1\) outputs, preserving their
error probabilities. Throughout the proof, \(n\) is the padded blocklength.

Next let us introduce some definitions to simplify the notation. For $i\in\{1,2\}$, we define the normalized terms,
\begin{equation}\label{eq:normalizations}
 \X_i=\frac{X_i}{\sqrt{P_i}},\qquad
 \V_i=\frac{V_i}{\sqrt{B_i}},\qquad
 \Y_i=\frac{Y_i}{\sqrt{P_i+B_i}}.
\end{equation}
For independent zero-mean inputs these vectors have power at most one, with equality at full power. We call the squared coefficient of a normalized input its \emph{weight}.
In \(\V_i\) the weight of \(\X_j\) is \(\ev{i}=1-1/B_i\). In \(\Y_1\)
the two weights are
\begin{equation}\label{eq:weights}
 \ey{1}{1}=\frac{P_1}{P_1+B_1},\qquad
 \ey{1}{2}=\frac{h_{12}^2P_2}{P_1+B_1}=(1-\ey{1}{1})\ev{1}.
\end{equation}
Note that 
\begin{align}\label{eq:plessthanone}
\ey{1}{1}+\ey{1}{2}<1
\end{align}
i.e., the maximum power contributed by the signals in $\Y_1$ is less than $1$ because the normalized observation $\Y_1$ also contains noise. The weights in \(\Y_2\) follow by exchanging the indices.
For \(0\le\eta<1\) and \(j\ne i\), define
\begin{equation}\label{eq:observation}
 V_i[\eta]\overset{\mathrm d}{=}\sqrt{\eta}\,\X_j+\sqrt{1-\eta}\,Z,
 \qquad Z\sim\mathcal N(0,I_n),\quad Z\mathrel{\perp\!\!\!\perp}(\X_1,\X_2).
\end{equation}
The notation $\overset{\mathrm d}{=}$ means equivalence in distribution. The signal power in \(V_i[\eta]\) is \(\eta n^{-1}\E\|\X_j\|^2\),
and \(h(V_i[\ev{i}])=h(\V_i)\).
\subsection{Fano's Inequality and Entropy Comparisons}\label{sec:Fano}
Fano's inequality bounds the sum-rate as,
\begin{equation}\label{eq:fano}
 n(R_1+R_2)
 \le I(X_1;Y_1)+I(X_2;Y_2)+o(n).
\end{equation}
It therefore suffices to show that \(\sum_{i=1}^2 I(X_i;Y_i)\le n\RT\).
For each \(i\), \(Y_i=X_i+V_i\) and \(X_i\) is independent of \(V_i\).
Using the normalizations in~\eqref{eq:normalizations}, we obtain
\[
 I(X_i;Y_i)=h(Y_i)-h(V_i)
 =h(\Y_i)-h(\V_i)+\frac n2\log\left(1+\frac{P_i}{B_i}\right).
\]
 Pairing
each output with the disturbance that contains the same transmitted codeword
gives
\begin{equation}\label{eq:pair}
 n\RT-I(X_1;Y_1)-I(X_2;Y_2)
 =\big[h(\V_2)-h(\Y_1)\big]+\big[h(\V_1)-h(\Y_2)\big].
\end{equation}
We will show that the sum on the right is nonnegative. To do so, we construct an
\(m\)-step path from \(\V_2\) to \(\Y_1\) and bound its net entropy change by
summing the comparisons between consecutive tuples. The corresponding bound for the path from \(\V_1\) to \(\Y_2\) is obtained by symmetry.

We first compare the entropies of 
\(\V_2\) and \(\Y_1\). For this comparison without loss of generality we will treat both $h_{12}$ and $h_{21}$ as positive. For example, if \(h_{12}<0\), replacing \((h_{12},X_2)\) by \((-h_{12},-X_2)\)
leaves both observations unchanged. If \(h_{21}<0\), then \(-\V_2\) has the desired positive coefficient and \(h(-\V_2)=h(\V_2)\). Recall that each of $\V_2,\Y_1$ is represented as a single row vector of length $n$. We write vectors as (length $n$ by default) rows and use semicolons for vertical
stacking. Throughout the proof, \(h(Z)\) denotes the entropy of an
\(n\)-dimensional standard Gaussian vector. Note that $h(Z)=0.5n\log(2\pi e)$.

\subsection{Endpoint tuples}\label{sec:endpoints}
We will need a large enough positive integer $m$ for the converse. As a convenient choice, it suffices to choose $m$ large enough so that
\begin{align}\label{eq:mlarge}
\ey{1}{1}+\ey{1}{2}+\frac{\ey{2}{2}}{m}<1.
\end{align}

First we spread each of $\V_2,\Y_1$ evenly over \(m\) rows, \(m\ge1\), each of length $n$.  Let \(Z^{(1)},\ldots,Z^{(m-1)}\) be independent standard Gaussian rows,
independent of the inputs and channel noises. Choose a rotation matrix (an orthogonal \(m\times m\)
matrix) \(H_m\) with first column \(m^{-1/2}(1,\ldots,1)^{\mathsf T}\), and define
\begin{equation}\label{eq:endpoints}
 T_0=H_m[\V_2;Z^{(1)};\ldots;Z^{(m-1)}],\qquad
 T_m=H_m[\Y_1;Z^{(1)};\ldots;Z^{(m-1)}].
\end{equation}
 Including the same $Z^{(\ell)}$ terms in both $T_0$ and $T_m$ is of no significance. Indeed, only the marginals of \(T_0\) and \(T_m\) will matter in the proof. The first column of \(H_m\)
gives every row the same coefficient \(1/\sqrt m\) on the original observation.
Thus the squared coefficients of \((\X_1,\X_2)\) in each row are
\((\ev{2}/m,0)\) in \(T_0\) and \((\ey{1}{1}/m,\ey{1}{2}/m)\) in \(T_m\).
Orthogonal transformations preserve joint entropy, so we have
\begin{equation}\label{eq:entropyend}
 h(T_0)=h(\V_2)+(m-1)h(Z),\qquad
 h(T_m)=h(\Y_1)+(m-1)h(Z).
\end{equation}
Thus \(h(T_m)-h(T_0)=h(\Y_1)-h(\V_2)\).

Let us use \(m=3\) as a running example to make the notation explicit. Following the rotation (spreading), we have,
\begin{align}\label{eq:example-endpoints}
 T_0=[V^{(1)};V^{(2)};V^{(3)}],\qquad
 T_3=[Y^{(1)};Y^{(2)};Y^{(3)}],
\end{align}
where
 \begin{align}\label{eq:example-rows}
 V^{(1)}=\sqrt{\ev{2}/3}\,\X_1+N_1^{(0)},&&
 Y^{(1)}=\sqrt{\ey{1}{1}/3}\,\X_1+\sqrt{\ey{1}{2}/3}\,\X_2+N_1^{(3)},\\
 V^{(2)}=\sqrt{\ev{2}/3}\,\X_1+N_2^{(0)},&&
 Y^{(2)}=\sqrt{\ey{1}{1}/3}\,\X_1+\sqrt{\ey{1}{2}/3}\,\X_2+N_2^{(3)},\\
 V^{(3)}=\sqrt{\ev{2}/3}\,\X_1+N_3^{(0)},&&
 Y^{(3)}=\sqrt{\ey{1}{1}/3}\,\X_1+\sqrt{\ey{1}{2}/3}\,\X_2+N_3^{(3)}.
 \end{align}
Here \(N_i^{(k)}\) is the noise in row \(i\) of \(T_k\). Within each tuple the noises
are jointly Gaussian with zero mean, independent of the inputs, and generally \emph{correlated}
across rows. It will be convenient to specify the covariance of noise somewhat indirectly as follows. Suppose we replace \(\X_1,\X_2\) by independent standard (i.i.d. zero mean unit variance)
Gaussian vectors $\X_{1G},\X_{2G}$ (\emph{reference inputs}). Under these {reference inputs}, \(\V_2\) and \(\Y_1\) are each
standard Gaussian. By the orthogonality of \(H_m\) in~\eqref{eq:endpoints}, both $T_0$ and $T_m$ then have independent standard Gaussian rows with identity covariance. Since the noise covariances are the same for every input distribution, subtracting the signal covariance under the reference inputs from the identity gives us the noise covariance as follows,
\begin{equation}\label{eq:example-covariances}
 \begin{aligned}
 \operatorname{Cov}(N_i^{(0)},N_j^{(0)})
 &=\left(\mathbf{1}_{\{i=j\}}-\frac{\ev{2}}{3}\right)I_n,\\
 \operatorname{Cov}(N_i^{(3)},N_j^{(3)})
 &=\left(\mathbf{1}_{\{i=j\}}-\frac{\ey{1}{1}+\ey{1}{2}}{3}\right)I_n.
 \end{aligned}
\end{equation}

\subsection{Intermediate tuples and the power-transfer path}\label{sec:path}
To pass from \(T_0\) to \(T_m\), we replace one unmixed row (containing $\X_1$ but no $\X_2$) by a mixed row (containing both $\X_1,\X_2$)
at each step, starting with the first row. For \(0\le k\le m\), the tuple with \(k\) mixed rows is
 \begin{align}\label{eq:intermediate}
 T_k=[Y^{(1)};\ldots;Y^{(k)};V^{(k+1)};\ldots;V^{(m)}]\in\mathbb R^{m\times n},
 \end{align}
where
\begin{align}
 \mbox{(Mixed rows) $1\le i\le k$:}&& Y^{(i)}&=\sqrt{\frac{\ey{1}{1}}{m}}\,\X_1 +\sqrt{\frac{\ey{1}{2}}{m}}\,\X_2+N_i^{(k)},\\
 \mbox{(Unmixed rows) $k<j\le m$:}&& V^{(j)}&=\sqrt{\frac{\ev{2}}{m}}\,\X_1+N_j^{(k)}.
 \end{align}
The notation \(Y^{(i)}\) or \(V^{(j)}\) specifies the row type and position.
As at the endpoints $T_0, T_m$, the noises in $T_k$ are jointly zero-mean Gaussian and independent of
the inputs. We call rows \emph{jointly normalized} when they are independent
standard Gaussians under the reference inputs. The total covariance is then
the identity, and subtracting the signal covariance under the reference inputs
uniquely determines the zero-mean Gaussian noise distribution. 

Let us show that the noise covariance thus specified is positive definite as follows. The squared coefficients of \(\X_1\)  in \(T_k\) sum to \((1-k/m)\ev{2}\) over rows $k+1:m$. Over the remaining rows $1:k$, the corresponding sums for
\(\X_1\) and \(\X_2\) are \((k/m)\ey{1}{1}\) and \((k/m)\ey{1}{2}\), respectively. Under the reference inputs $\X_{1G},\X_{2G}$ suppose $K_{T_k}^X$ is the $m\times m$ signal covariance matrix across the $m$ rows of $T_k$ at a single channel-use index. Then we have,
\begin{align}
\mbox{Trace}(K_{T_k}^X)&=\left(1-\frac{k}{m}\right)\ev{2}+\frac{k}{m}\left(\ey{1}{1}+\ey{1}{2}\right)\\
&\stackrel{\eqref{eq:fixed}}{\leq} \ey{1}{1}+\ey{1}{2}\label{eq:tracebound}\\
&\stackrel{\eqref{eq:plessthanone}}{<}1
\end{align}
Let $\lambda_{\max}(K_{T_k}^X)$ be the largest eigenvalue of $K_{T_k}^X$. Then we have $\lambda_{\max}(K_{T_k}^X)\leq \mbox{Trace}(K_{T_k}^X)<1$, and therefore the corresponding noise covariance matrix $K_{T_k}^N=I_m-K_{T_k}^X$ is positive definite, as is the full noise covariance matrix $K_{T_k}^N\otimes I_n$.

The power-transfer path comprises $m$ steps, with the $k^{th}$ step, $1\leq k\leq m$, corresponding to the transformation \(T_{k-1}\to T_k\). Each step uses its own coupling of the two tuples. 

For \(m=3\), the power-transfer path is
\begin{equation}\label{eq:example-path}
 \underbrace{[V^{(1)};V^{(2)};V^{(3)}]}_{T_0}
 \longrightarrow \underbrace{[Y^{(1)};V^{(2)};V^{(3)}]}_{T_1}
 \longrightarrow \underbrace{[Y^{(1)};Y^{(2)};V^{(3)}]}_{T_2}
 \longrightarrow \underbrace{[Y^{(1)};Y^{(2)};Y^{(3)}]}_{T_3}.
\end{equation}
The two intermediate tuples are written explicitly as,
{\renewcommand{\arraystretch}{1.12}%
\begin{equation}\label{eq:intermediate-example}
 T_1=\begin{pmatrix}
 \sqrt{\ey{1}{1}/3}\,\X_1+\sqrt{\ey{1}{2}/3}\,\X_2+N_1^{(1)}\,\\
 \sqrt{\ev{2}/3}\,\X_1+N_2^{(1)}\\
 \sqrt{\ev{2}/3}\,\X_1+N_3^{(1)}
 \end{pmatrix},\quad
 T_2=\begin{pmatrix}
 \sqrt{\ey{1}{1}/3}\,\X_1+\sqrt{\ey{1}{2}/3}\,\X_2+N_1^{(2)}\,\\
 \sqrt{\ey{1}{1}/3}\,\X_1+\sqrt{\ey{1}{2}/3}\,\X_2+N_2^{(2)}\\
 \sqrt{\ev{2}/3}\,\X_1+N_3^{(2)}
 \end{pmatrix}.
\end{equation}}%

\begin{figure}[!htb]
\centering
\begin{tikzpicture}[x=4.05cm,y=1cm,font=\small,
  axis/.style={ink!75,line width=.45pt,-{Stealth[length=1.85mm]}},
  series/.style={line width=1pt,line cap=round},
  mark/.style={draw=#1,fill=white,line width=.85pt},
  tag/.style={sloped,above=3pt,inner sep=0pt}]
 \foreach \k in {1,2,3}
   \draw[ink!32,thin,densely dotted] (\k,0) -- (\k,{max(.94*\k,.72*(3-\k))});
 \draw[axis] (0,0) -- (3.18,0) node[right,ink] {\(k/m\)};
 \draw[axis] (0,0) -- (0,3.06) node[above right,ink] {Sum of squared coefficients};
 \draw[series,ink,dash pattern=on 5pt off 2.4pt] (0,2.16) -- (3,0)
   node[pos=.215,tag] {Single-input rows \(\ (1-k/m)\ev{2}\)};
 \draw[series,tealblue] (0,0) -- (3,2.82)
   node[pos=.785,tag] {Mixed rows \(\ (k/m)\ey{1}{1}\)};
 \draw[series,copper,dash pattern=on .8pt off 2.1pt] (0,0) -- (3,.72)
   node[pos=.897,tag] {Mixed rows \(\ (k/m)\ey{1}{2}\)};
 \foreach \k in {0,1,2,3}
   \draw[mark=ink] (\k,{.72*(3-\k)}) circle[radius=1.65pt];
 \foreach \k in {1,2,3}{
   \draw[mark=tealblue] (\k,{.94*\k}) circle[radius=1.65pt];
   \draw[mark=copper] (\k,{.24*\k}) circle[radius=1.65pt];
 }
 \draw[mark=ink] (0,0) circle[radius=1.65pt];
 \foreach \k/\s in {0/0,1/{1/3},2/{2/3},3/1}{
   \node[anchor=base] at (\k,-.45) {\(\s\)};
   \node[ink,inner sep=0pt] (T\k) at (\k,-.93) {\(T_{\k}\)};
 }
 \foreach \k/\j in {0/1,1/2,2/3}
   \draw[ink!58,line width=.45pt,-{Stealth[length=1.7mm]}] ([xshift=6pt]T\k.east) -- ([xshift=-6pt]T\j.west);
\end{tikzpicture}
\caption{For \(m=3\), each step from \(T_0\) to \(T_3\) replaces one single-input row by a mixed row. For example, in \(T_1\) with \(m=3\), the three sums of squared coefficients are
\(2\ev{2}/3\), \(\ey{1}{1}/3\), and \(\ey{1}{2}/3\), respectively.}
\label{fig:path}
\end{figure}
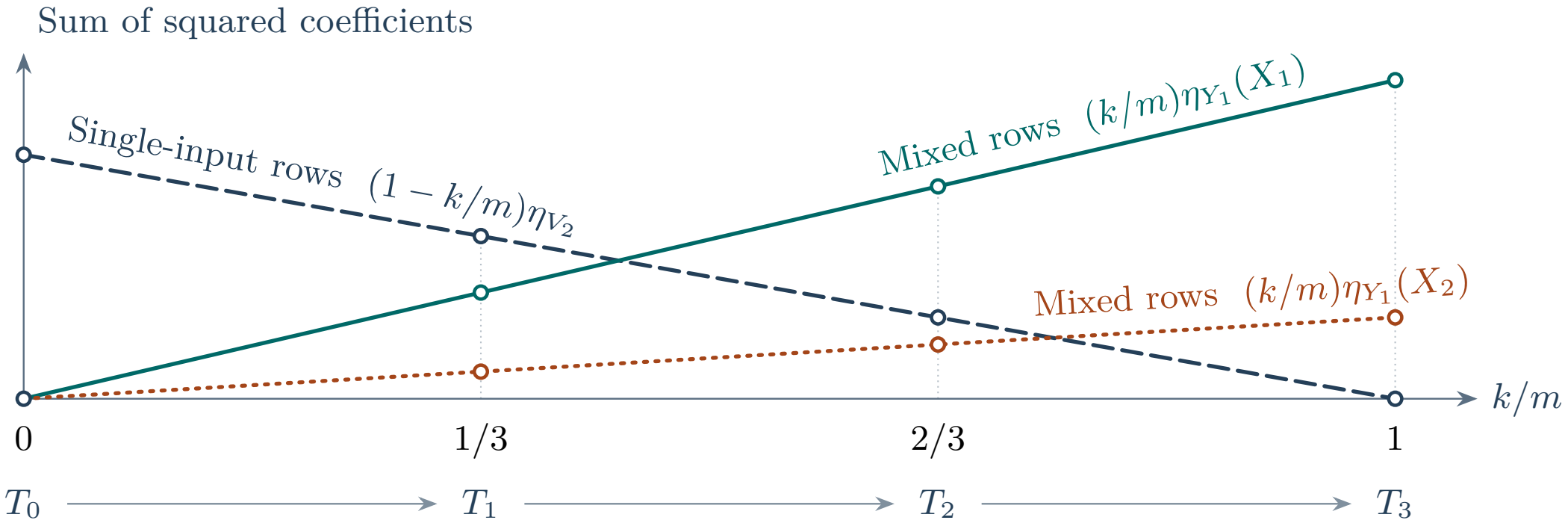
Fig.~\ref{fig:path} shows the sums of squared coefficients along this path for $m=3$.

\subsection{Rotation at Step \texorpdfstring{\(k\)}{k}}\label{sec:rotation}
\begin{figure}[!htb]
\centering
\begin{tikzpicture}[font=\small,>=Stealth,
  marked/.style={draw=#1,fill=#1!6,line width=.55pt,minimum width=1.24cm,minimum height=.65cm},
  link/.style={-{Stealth[length=2.1mm]},line width=.8pt}]
  \node[anchor=east] at (-.05,0) {\([T_{k-1};\cvk]\)};
  \node[anchor=east] at (-.05,-1.57) {\([T_k;\cyk]\)};
  \foreach \y in {0,-1.57}{
    \node at (1.55,\y) {\(Y^{(1)},\ldots,Y^{(k-1)}\)};
    \node at (6.75,\y) {\(V^{(k+1)},\ldots,V^{(m)}\)};
  }
  \node[marked=tealblue] (Yin)  at (4.05,0)     {\(V^{(k)}\)};
  \node[marked=tealblue] (Vout) at (4.05,-1.57) {\(Y^{(k)}\)};
  \node[marked=copper] (Cin)    at (9.45,0)     {\(\cvk\)};
  \node[marked=copper] (Cout)   at (9.45,-1.57) {\(\cyk\)};
  \draw[link,tealblue] (Yin.south)--(Vout.north);
  \draw[link,copper] (Cin.south)--(Cout.north);
  \draw[ink!65,densely dotted] (4.05,-.785)--(9.45,-.785)
    node[midway,fill=white,text=ink,inner xsep=5pt] {one rotation by \(\varphi\)};
\end{tikzpicture}
\caption{Step \(k\) on the path \(T_0\to T_m\). A clockwise rotation maps the two marked rows
\([V^{(k)};\cvk]\) to \([Y^{(k)};\cyk]\).}
\label{fig:step}
\end{figure}
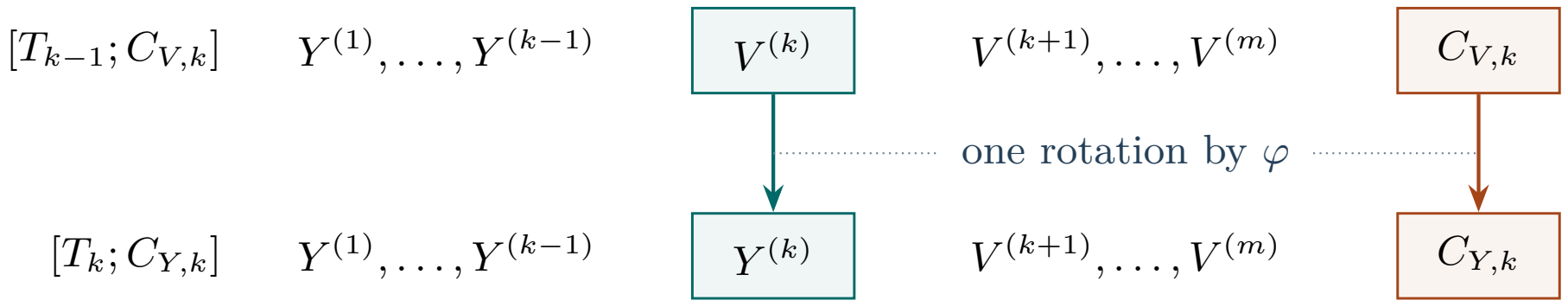
At step \(k\), for \(k=1,\ldots,m\), the rotation maps \(T_{k-1}\) to \(T_k\).
It replaces \(V^{(k)}\) by \(Y^{(k)}\) and leaves the other \(m-1\) rows
unchanged. The change from \(V^{(k)}\) to \(Y^{(k)}\) is implemented as a rotation in an augmented space, where we first append an auxiliary input row \(\cvk\) and then rotate $(V^{(k)},\cvk)$ together to obtain as output $(Y^{(k)},\cyk)$, where $\cyk$ is an auxiliary output row. An important feature of the rotation is that $\cyk$ contains no signal term from $X_1$. Fig.~\ref{fig:step} illustrates this transformation.

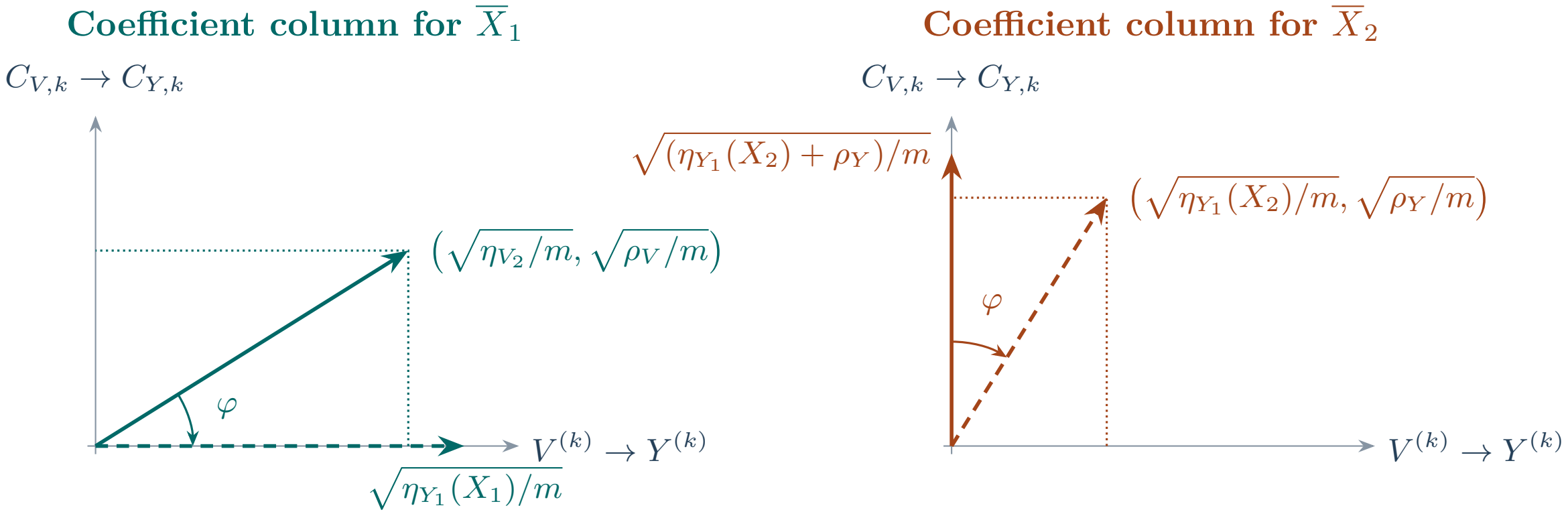
\begin{figure}[!htb]
\centering
\begin{tikzpicture}[font=\small,
  ax/.style={draw=ink!55,thin,-{Stealth[length=1.65mm]}},
  vec/.style={line width=1.05pt,-{Stealth[length=2.6mm,width=2mm]}},
  before/.style={vec,dash pattern=on 3.5pt off 2.4pt},
  projection/.style={densely dotted,semithick},
  angle/.style={semithick,-{Stealth[length=1.5mm,width=1.2mm]}}]
  \foreach \offset/\tone/\idx in {0/tealblue/1,8.45/copper/2}{
    \begin{scope}[shift={(\offset,0)}]
      \node[\tone,font=\normalsize\bfseries] at (1.97,4.18) {Coefficient column for \(\X_{\idx}\)};
      \draw[ax] (-.08,0)--(4.18,0);
      \draw[ax] (0,-.08)--(0,3.26);
      \node[ink] at (0,3.61) {\(\cvk\to\cyk\)};
      \node[ink,anchor=west] at (4.18,0) {\(V^{(k)}\to Y^{(k)}\)};
    \end{scope}
  }
  \begin{scope}[tealblue]
    \coordinate (L) at (32:3.64);
    \draw[projection] (L|-0,0)--(L)--(L-|0,0);
    \draw[before] (0,0)--(3.64,0);
    \draw[vec] (0,0)--(L);
    \draw[angle] (32:.96) arc (32:0:.96);
    \node at (16:1.35) {\(\varphi\)};
    \node[below=2pt] at (3.64,0) {\(\sqrt{\ey{1}{1}/m}\)};
    \node[anchor=west] at ([xshift=2pt]L) {\(\big(\sqrt{\ev{2}/m},\sqrt{\rhoV/m}\big)\)};
  \end{scope}
  \begin{scope}[shift={(8.45,0)},copper]
    \coordinate (R) at (58:2.89);
    \draw[projection] (R|-0,0)--(R)--(R-|0,0);
    \draw[before] (0,0)--(R);
    \draw[vec] (0,0)--(0,2.89);
    \draw[angle] (90:1.03) arc (90:58:1.03);
    \node at (74:1.45) {\(\varphi\)};
    \node[anchor=east] at (-.08,2.89) {\(\sqrt{(\ey{1}{2}+\rhoY)/m}\)};
    \node[anchor=west] at ([xshift=2pt]R) {\(\big(\sqrt{\ey{1}{2}/m},\sqrt{\rhoY/m}\big)\)};
  \end{scope}
\end{tikzpicture}
\caption{Clockwise rotation of the two coefficient columns by \(\varphi\). The horizontal and vertical coordinates give the coefficients in rows \(k\) and \(m+1\),
respectively. 
Solid vectors show the starting coordinates in \([V^{(k)};\cvk]\).
Dashed vectors show the resulting coordinates in \([Y^{(k)};\cyk]\).
From the two right triangles we have \(\rhoV/\ev{2}=\tan^2\varphi=\ey{1}{2}/\rhoY\).}
\label{fig:rotation}
\end{figure}

We use a clockwise rotation by \(\varphi>0\), defined by
\begin{equation}\label{eq:rotation}
 \begin{pmatrix}Y^{(k)}\\ \cyk\end{pmatrix}
 =Q(\varphi)\begin{pmatrix}V^{(k)}\\ \cvk\end{pmatrix},
 \qquad
 Q(\varphi)=\begin{pmatrix}\cos\varphi&\sin\varphi\\ -\sin\varphi&\cos\varphi\end{pmatrix}.
\end{equation}
Note that the rotation does not depend on $k$. The rotation acts on each column of signal coefficients,  as shown in Fig.~\ref{fig:rotation}. 

To deduce the value of $\varphi$, consider the coefficients for $\X_1$. 
The starting row \(V^{(k)}\) has $\sqrt{\ev{2}/m}$ as coefficient of \(\X_1\), while $Y^{(k)}$ has $\sqrt{\ey{1}{1}/m}$. Define 
\begin{align}\label{eq:defrhoV}
\rho_V\triangleq \ey{1}{1}-\ev{2}.
\end{align}
It follows from ~\eqref{eq:fixed} that $\rho_V\geq 0$. Thus, the transformation $V^{(k)}\rightarrow Y^{(k)}$ needs for the input $\X_1$ an additional power transfer in the amount $\rho_V/m$. Since rotations preserve power, this must come from $\cvk$, fixing the $\X_1$ coefficient in $\cvk$ as $\sqrt{\rho_V/m}$. Now, since \(\cyk\) can contain no \(\X_1\) by design, we have (as shown on the left side of Fig. \ref{fig:rotation})
\begin{equation}\label{eq:col-one}
 Q(\varphi)\begin{pmatrix}\sqrt{\ev{2}/m}\\ \sqrt{\rhoV/m}\end{pmatrix}
 =\begin{pmatrix}\sqrt{\ey{1}{1}/m}\\0\end{pmatrix}.
\end{equation}
This fixes \(\cos\varphi=\sqrt{\ev{2}/\ey{1}{1}}\).
Since \(0<\ev{2}<\ey{1}{1}\), this determines a unique \(\varphi\in(0,\pi/2)\).

Write \(\rhoY/m\) for the squared coefficient of \(\X_2\) in \(\cyk\). Let us deduce the value of $\rhoY$ next.

Since \(V^{(k)}\) contains no \(\X_2\), the total power of $\X_2$ in $(Y^{(k)},\cyk)$, i.e., $(\ey{1}{2}+\rhoY)/m$ must come from $\cvk$. This gives us the $\X_2$ coefficient in $\cvk$ as  $\sqrt{(\ey{1}{2}+\rhoY)/m}$. As illustrated in the right half of Fig. \ref{fig:rotation} we have
\begin{equation}\label{eq:col-two}
 Q(\varphi)\begin{pmatrix}0\\ \sqrt{(\ey{1}{2}+\rhoY)/m}\end{pmatrix}
 =\begin{pmatrix}\sqrt{\ey{1}{2}/m}\\ \sqrt{\rhoY/m}\end{pmatrix}.
\end{equation}
Reading the angle from both triangles in Fig.~\ref{fig:rotation} gives
\begin{equation}\label{eq:matrix}
 \rhoY=\frac{\ev{2}\,\ey{1}{2}}{\rhoV}.
\end{equation}
The auxiliary observations are thus
\begin{equation}\label{eq:auxiliary}
 \cyk=\sqrt{\frac{\rhoY}{m}}\,\X_2+N_{Y,k},\qquad
 \cvk=\sqrt{\frac{\rhoV}{m}}\,\X_1+\sqrt{\frac{\ey{1}{2}+\rhoY}{m}}\,\X_2+N_{V,k}.
\end{equation}
The noise rows in \((T_k,\cyk)\) are jointly zero-mean Gaussian and independent of \((\X_1,\X_2)\), with covariance determined indirectly by the fact that under the standard Gaussian reference inputs $(\X_{1G},\X_{2G})$ we require all $(m+1)n$ elements of \((T_k,\cyk)\) to be i.i.d. standard Gaussian. The rotation map between \((T_k,\cyk)\) and $(T_{k-1},\cvk)$ ensures that the same is true for the latter as well, and fixes the joint distribution of $(T_k,\cyk,T_{k-1},\cvk)$ for step \(k\).

To see that the noise covariance thus specified is valid, we note that for $(T_k,\cyk)$ the $(m+1)\times(m+1)$ signal covariance matrix $K_{T_k,\cyk}^X$ across the $m+1$ rows of $(T_k,\cyk)$ at a single channel-use index under reference standard Gaussian inputs satisfies 
\begin{align}
\lambda_{\max}(K_{T_k,\cyk}^X)&\leq \mbox{Trace}(K_{T_k,\cyk}^X)\\
&=\mbox{Trace}(K_{T_k}^X)+\rhoY/m\\
&\stackrel{\eqref{eq:tracebound}}{\leq} \ey{1}{1}+\ey{1}{2}+\rhoY/m\\
&\stackrel{\eqref{eq:matrix}\eqref{eq:fixed}}{<} \ey{1}{1}+\ey{1}{2}+\ey{2}{2}/m,\label{eq:rhobound}\\
&\stackrel{\eqref{eq:mlarge}}{<} 1,
\end{align}
and therefore the corresponding noise covariance matrix $K_{T_k,\cyk}^N=I_{m+1}-K_{T_k,\cyk}^X$ is positive definite, as is the full $(m+1)n\times (m+1)n$ noise covariance matrix $K_{T_k,\cyk}^N\otimes I_n$. For~\eqref{eq:rhobound}, substituting the weights in~\eqref{eq:matrix}
gives \(\ev{1}+\rhoY=h_{12}^2P_2/[B_1(1-h_{21}^2B_1)]\). Therefore
\begin{align}
 \ey{2}{2}-\rhoY>\ey{2}{2}-(\ev{1}+\rhoY)
 =\frac{P_2(1-u_1^2-u_2^2/B_2)}{(P_2+B_2)B_1(1-h_{21}^2B_1)}
 \ge0\label{eq:ev1rmn}
\end{align}
by~\eqref{eq:fixed}. The denominator is positive since the same condition
gives \(h_{21}^2B_1\le 1/B_1<1\) for \(h_{12}\ne0\).

The inverse rotation preserves joint normalization and gives the first \(m\)
rows the prescribed signal coefficients of \(T_{k-1}\). Joint normalization
then fixes their Gaussian noise law as in Section~\ref{sec:path}, so the retained rows have the prescribed
law of \(T_{k-1}\) for the actual inputs as well. Since a rotation preserves joint
entropy, we have \(h(T_k,\cyk)=h(T_{k-1},\cvk)\).
Applying the chain rule of entropy, we obtain
\begin{equation}\label{eq:step}
 h(T_k)-h(T_{k-1})=h(\cvk\given T_{k-1})-h(\cyk\given T_k).
\end{equation}

\subsection{Lower bound on \texorpdfstring{\(h(\cyk\mid T_k)\)}{h(C\_Y,k | T\_k)}}\label{sec:conditional}
For our lower bound, since conditioning reduces entropy, we have $h(\cyk\mid T_k)\geq h(\cyk\mid T_k,\X_1)$. With this additional conditioning on \(\X_1\), we use the unmixed rows to predict the noise in the mixed rows. 

Set \(t=k/m\). Apply an orthogonal transformation to $T_k$ to collect a normalized sum of all mixed rows (rows $1:k$) into a new row $Y_{\rm sum}$, and a normalized sum of all unmixed rows (rows $k+1:m$) into a new row $V_{\rm sum}$ (absent if $k=m$). The other outputs of the orthogonal transformation have zero signal coefficients, so they consist only of independent standard Gaussian noise independent of the retained sums and \(\cyk\). They
can be dropped from the conditioning. We have,
\begin{align}
 Y_{\rm sum}
 &=\sqrt{t\ey{1}{1}}\,\X_1+\sqrt{t\ey{1}{2}}\,\X_2+N_Y,\\
 V_{\rm sum}
 &=\sqrt{(1-t)\ev{2}}\,\X_1+N_V .
\end{align}
Suppose $k<m$. Then, given \(\X_1\), we can subtract its
known contribution, so that conditioning on $(V_{\rm sum},\X_1)$ is equivalent to conditioning on $(N_V,\X_1)$. Recall that under the reference (i.i.d. standard Gaussian) inputs, \(Y_{\rm sum}\), \(V_{\rm sum}\), and \(\cyk\)
have identity covariance. Each noise cross-covariance therefore cancels
any contribution from the signal covariance. Set \(d=1-(1-t)\ev{2}\).
Using~\eqref{eq:auxiliary}, we obtain
\begin{align}
 \operatorname{Cov}(N_V)&=dI_n,\\
 \operatorname{Cov}(N_Y,N_V)&=-\sqrt{t\ey{1}{1}(1-t)\ev{2}}\,I_n,\\
 \operatorname{Cov}(N_{Y,k},N_V)&=0,\\
 \operatorname{Cov}(N_{Y,k},N_Y)&=-\sqrt{t\ey{1}{2}\rhoY/m}\,I_n .
\end{align}

From $Y_{\rm sum}$, subtracting the known \(\X_1\) term and the linear
estimate of \(N_Y\) based on \(N_V\), we are left with,
\begin{equation}\label{eq:regressed-mixed}
{Y}'_{\rm sum}= \sqrt{t\ey{1}{2}}\,\X_2+\widetilde N_Y,\qquad
 \widetilde N_Y=N_Y+\frac{\sqrt{t\ey{1}{1}(1-t)\ev{2}}}{d}\,N_V .
\end{equation}
By construction \(\operatorname{Cov}(\widetilde N_Y,N_V)=0\).
Since \(\operatorname{Cov}(N_{Y,k},N_V)=0\) as well, the jointly Gaussian
pair \((\widetilde N_Y,N_{Y,k})\) is independent of \(N_V\). Thus after
conditioning on \(\X_1\) and making the indicated subtraction, conditioning on
\(N_V\) has no further effect on the conditional entropy of \(\cyk\).

The noise variance per coordinate in~\eqref{eq:regressed-mixed} is
\(1-t\ey{1}{2}-t\ey{1}{1}/d\): the prediction removes
\(t\ey{1}{1}(1-t)\ev{2}/d\) from the variance \(1-t\ey{1}{1}-t\ey{1}{2}\).
The total variance under the reference input is therefore \(1-t\ey{1}{1}/d\).
Dividing by its square root gives a normalized observation of \(\X_2\),
\begin{align}
\Y'_{\rm sum}=\frac{{Y}'_{\rm sum}}{\sqrt{1-t\ey{1}{1}/d}}=\sqrt{\eta_*}\X_2+\frac{\widetilde{N}_Y}{\sqrt{1-t\ey{1}{1}/d}}
\end{align}
with signal weight
\begin{equation}\label{eq:regressed-weight}
 \eta_*=\frac{t\ey{1}{2}}{1-t\ey{1}{1}/d}\le t\ev{1},
\end{equation}
because \(d\ge t\) and \(\ey{1}{2}=(1-\ey{1}{1})\ev{1}\) by \eqref{eq:weights}.
For \(k=m\), $V_{\rm sum}$ is absent and we subtract only the known
\(\X_1\) term. In this case~\eqref{eq:regressed-weight} holds with \(t=d=1\)
and \(\eta_*=\ev{1}\).

The subtraction in~\eqref{eq:regressed-mixed} leaves the cross-covariance
with \(N_{Y,k}\) unchanged, since \(N_V\) is uncorrelated with \(N_{Y,k}\).
After rescaling, the noise cross-covariance is Cov$(N_{Y,k}, \Y'_{\rm sum})=-\sqrt{\eta_*\rhoY/m}\,I_n$. This cancels their shared signal covariance,
so \((\Y'_{\rm sum}, \cyk)\) have identity reference covariance.
We combine these two observations of \(\X_2\) by rotating their signal
coefficient column into the first row. The first row has weight
\(\eta_*+\rhoY/m\), and the second is independent standard Gaussian noise. Since rotation preserves entropy, $h(\Y'_{\rm sum}, \cyk)=h\bigl(V_1[\eta_*+\rhoY/m]\bigr)+h(Z)$. Also note that $h(\Y'_{\rm sum})=h\bigl(V_1[\eta_*]\bigr)$. 
Thus, we have
\begin{align}
 h(\cyk\mid T_k)-h(Z)
 &\ge h(\cyk\mid T_k,\X_1)-h(Z)\\
 &=h(\cyk\mid \Y'_{\rm sum})-h(Z)\\
  &=h(\cyk, \Y'_{\rm sum})-h(\Y'_{\rm sum})-h(Z)\\
 &=h\bigl(V_1[\eta_*+\rhoY/m]\bigr)-h\bigl(V_1[\eta_*]\bigr)\\
 &\ge h\bigl(V_1[t\ev{1}+\rhoY/m]\bigr)-h\bigl(V_1[t\ev{1}]\bigr).
 \label{eq:increment}
\end{align}
The last inequality uses Lemma~\ref{lem:concave} in Appendix~\ref{app:prelim}: $h(V_1[\eta])$ is concave and 
an increment of a concave function over a fixed width is nonincreasing
in the starting point. The arguments lie in \([0,1)\) by~\eqref{eq:mlarge}
and \(\ev{1}+\rhoY\le\ey{2}{2}\) by \eqref{eq:ev1rmn}. 

\begin{figure}[!htb]
\centering
\begin{tikzpicture}[font=\small,text=ink,
  axis/.style={thin,ink!70,-{Stealth[length=1.8mm]}},
  guide/.style={densely dotted,ink!60}]
 \begin{scope}[xshift=8.32cm]
  \draw[axis] (0,0)--(6.65,0) node[right] {\(\eta\)};
  \draw[axis] (0,0)--(0,2.95) node[above] {\(h(V_1[\eta])\)};
  \draw[ink,domain=.2:6.05,samples=45] plot (\x,{2.68-.058*\x*\x});
  \foreach \x in {.65,3.2,5.85}{
   \draw[guide] (\x,0)--(\x,{2.68-.058*\x*\x});
   \fill[ink] (\x,{2.68-.058*\x*\x}) circle (1.5pt);
  }
  \draw[copper,thick] (.65,{2.68-.058*.65^2})--(3.2,{2.68-.058*3.2^2})
    node[midway,below=4pt,sloped] {Original chord};
  \draw[tealblue,thick] (3.2,{2.68-.058*3.2^2})--(5.85,{2.68-.058*5.85^2})
    node[midway,below=4pt,sloped] {Comparison chord};
  \node[below=3pt] at (.65,0) {\(\dfrac{k\ev{1}}m\)};
  \node[below=3pt] at (3.2,0) {\(\dfrac{k\ev{1}+\rhoY}m\)};
  \node[below=3pt] at (5.85,0) {\(\dfrac{(k+1)\ev{1}+\rhoY}m\)};
 \end{scope}
\end{tikzpicture}
\caption{By concavity of $h(V_1[\eta])$ the comparison chord has a slope less than or equal to the slope of the original chord to its left.}
\label{fig:chordsa}
\end{figure}
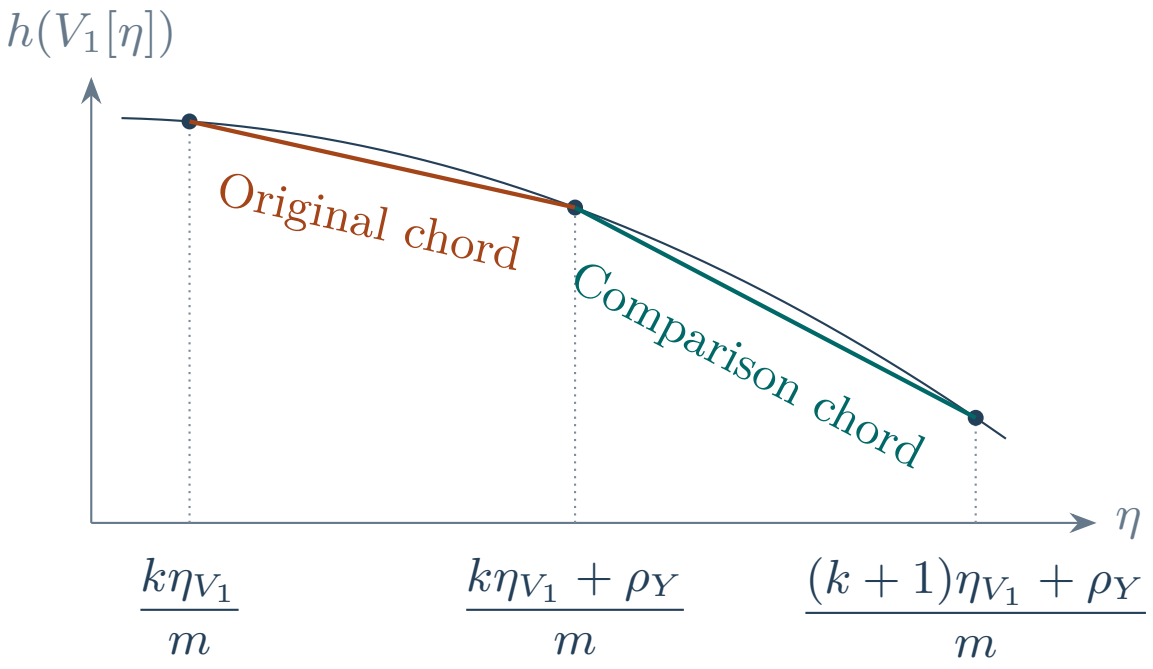

In the lower bound~\eqref{eq:increment}, each interval has width \(\rhoY/m\),
whereas consecutive starting points are \(\ev{1}/m\) apart.
The rightmost comparison endpoint $(t=k/m=1)$ satisfies
\[
 \ev{1}+\rhoY/m<\ev{1}+\frac{\ev{1}+\rhoY}{m}
 \stackrel{\eqref{eq:weights}\eqref{eq:ev1rmn}}{\le} \ey{1}{1}+\ey{1}{2}+\frac{\ey{2}{2}}{m}\stackrel{\eqref{eq:mlarge}}{<}1.
\]
To obtain adjacent intervals, compare each chord with the one of width
\(\ev{1}/m\) immediately to its right (Fig.~\ref{fig:chordsa}).
By concavity of \(h(V_1[\eta])\), the left chord has at least the slope of the right chord. Thus we have,
\begin{equation}\label{eq:right}
 h\left(V_1\!\left[\frac{k\ev{1}+\rhoY}{m}\right]\right)
 -h\left(V_1\!\left[\frac{k\ev{1}}{m}\right]\right)
 \ge \frac{\rhoY}{\ev{1}}
 \left[h\left(V_1\!\left[\frac{(k+1)\ev{1}+\rhoY}{m}\right]\right)
       -h\left(V_1\!\left[\frac{k\ev{1}+\rhoY}{m}\right]\right)\right].
\end{equation}

\subsection{Upper bound on \texorpdfstring{\(h(\cvk\mid T_{k-1})\)}{h(C\_V,k | T\_(k-1))}} 
\begin{figure}[!htb]
\centering
\begin{tikzpicture}[font=\small,text=ink,
  axis/.style={thin,ink!70,-{Stealth[length=1.8mm]}},
  guide/.style={densely dotted,ink!60}]
 \begin{scope}
  \draw[axis] (0,0)--(6.65,0) node[right] {\(\eta\)};
  \draw[axis] (0,0)--(0,2.95) node[above] {\(h(V_2[\eta])\)};
  \draw[ink,domain=.2:6.05,samples=45] plot (\x,{2.68-.058*\x*\x});
  \draw[guide] (1.45,0)--(1.45,{2.68-.058*1.45^2});
  \draw[guide] (4.85,0)--(4.85,{2.68-.058*4.85^2});
  \draw[tealblue,thick] (1.45,{2.68-.058*1.45^2})--(4.85,{2.68-.058*4.85^2})
     node[pos=.37,below=3pt,sloped] {Left chord};
  \draw[copper,thick,dashed,domain=3.7:6.05] plot (\x,{2.68-.058*4.85^2-.116*4.85*(\x-4.85)});
  \node[copper,anchor=west] at (5.67,1.06) {Tangent};
  \foreach \x in {1.45,4.85} \fill[ink] (\x,{2.68-.058*\x*\x}) circle (1.5pt);
  \node[below=3pt] at (1.45,0) {\(\dfrac{(m-k)\ev{2}}{m}\)};
  \node[below=3pt] at (4.85,0) {\(\dfrac{(m-k+1)\ev{2}}{m}\)};
 \end{scope}
\end{tikzpicture}
\caption{By concavity of $h(V_2[\eta])$, the left chord slope upper bounds the derivative.}
\label{fig:chordsb}
\end{figure}
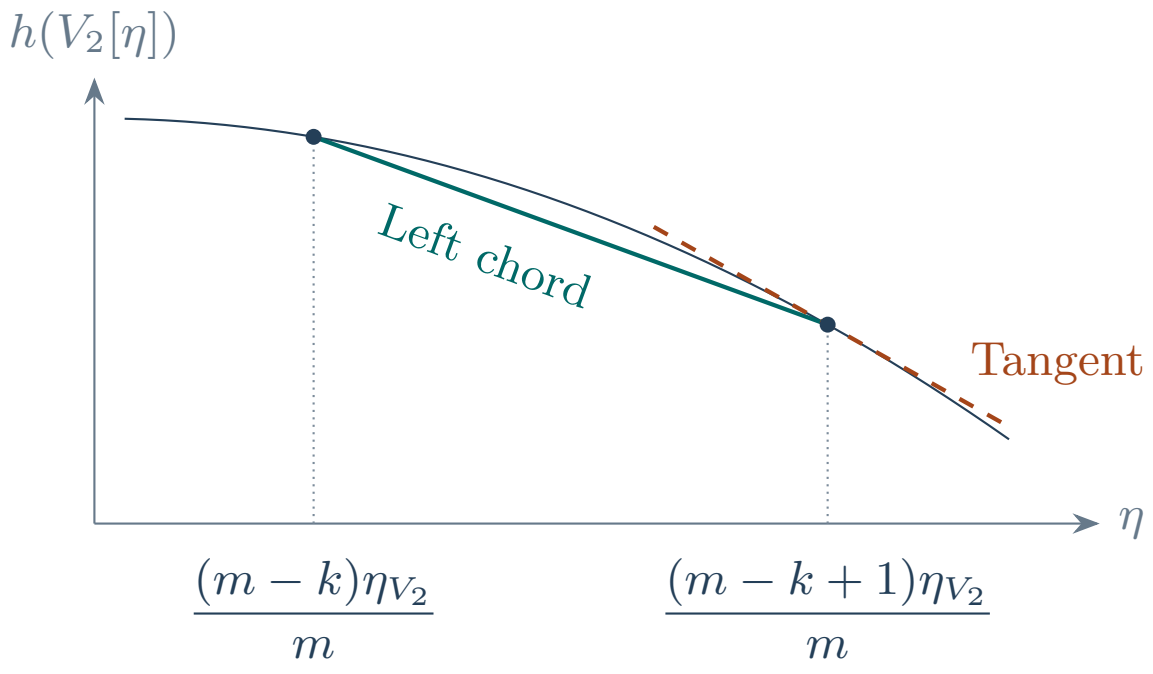

For the upper bound, retain only the normalized sum of the last \(m-k+1\)
rows of \(T_{k-1}\),
\begin{equation}\label{eq:normalized-sum}
 V=\frac{V^{(k)}+\cdots+V^{(m)}}{\sqrt{m-k+1}}
 \ \overset{\mathrm d}{=}\ V_2\!\left[\frac{(m-k+1)\ev{2}}{m}\right].
\end{equation}
Indeed, the coefficient of \(\X_1\) in each of these rows is
\(\sqrt{\ev{2}/m}\). An orthogonal transformation of the rows with \(V\) as
one output leaves \((V,\cvk)\) jointly normalized with nonsingular noise.
Applying Lemma~\ref{lem:tangent} in Appendix~\ref{app:prelim} with \(\eta=(m-k+1)\ev{2}/m\),
\(c=\rhoV/m\), and \(w=(\ey{1}{2}+\rhoY)/m\) gives
\begin{equation}\label{eq:upper-bound}
 h(\cvk\mid T_{k-1})-h(Z)
 \le h(\cvk\mid V)-h(Z)
 \le \left.\frac{\rhoV}{m}\,\frac{\mathrm d}{\mathrm d\eta}h(V_2[\eta])
      \right|_{\eta=(m-k+1)\ev{2}/m}.
\end{equation}
By Lemma~\ref{lem:concave} in Appendix~\ref{app:prelim}, \(h(V_2[\eta])\) is concave in \(\eta\).
As shown in Fig.~\ref{fig:chordsb}, the derivative above is at most the slope of the chord of width \(\ev{2}/m\)
immediately to its left. Thus
\begin{equation}\label{eq:left}
 h(\cvk\mid T_{k-1})-h(Z)
 \le \frac{\rhoV}{\ev{2}}
 \left[h\left(V_2\!\left[\frac{(m-k+1)\ev{2}}{m}\right]\right)
      -h\left(V_2\!\left[\frac{(m-k)\ev{2}}{m}\right]\right)\right].
\end{equation}

\subsection{Telescoping and completion of the converse}\label{sec:finish}
For \(m\) satisfying~\eqref{eq:mlarge} in Section~\ref{sec:endpoints}, the intervals in~\eqref{eq:left}
are adjacent, as are the comparison intervals in~\eqref{eq:right}.
Let us sum the lower bounds \eqref{eq:right} and the upper bounds~\eqref{eq:left} separately
over \(k\). In each sum, the entropies at the interior endpoints cancel, so that we have,
 \begin{align}
 \sum_{k=1}^m\big[h(\cyk\mid T_k)-h(Z)\big]
 &\ge\frac{\rhoY}{\ev{1}}\left[
 h\left(V_1\!\left[\ev{1}+\frac{\ev{1}+\rhoY}{m}\right]\right)
 -h\left(V_1\!\left[\frac{\ev{1}+\rhoY}{m}\right]\right)\right],\label{eq:sumfirst}\\
 \sum_{k=1}^m\big[h(\cvk\mid T_{k-1})-h(Z)\big]
 &\le\frac{\rhoV}{\ev{2}}\big[h(\V_2)-h(Z)\big].\label{eq:sumsecond}
 \end{align}
Recall from \eqref{eq:pair} that we seek to lower bound the difference $h(\V_2)-h(\Y_1)$. By~\eqref{eq:entropyend}, this is equal to $h(T_0)-h(T_m)$, and by~\eqref{eq:step}, it is equal to the sum in \eqref{eq:sumfirst} minus the sum in \eqref{eq:sumsecond}.

There is one issue that we need to address before combining \eqref{eq:sumfirst} and \eqref{eq:sumsecond}, and that is the presence of the shift $\delta\triangleq (\ev{1}+\rhoY)/m$ in \eqref{eq:sumfirst}. Since
\(h(V_1[\delta])\le h(Z)=h(V_1[0])\) by the principle that Gaussians maximize entropy,
\begin{align}
 &h(V_1[\ev{1}+\delta])-h(V_1[\delta])
   -\bigl[h(V_1[\ev{1}])-h(Z)\bigr] \notag\\
 &\ge h(V_1[\ev{1}+\delta])-h(V_1[\ev{1}])\\
& \ge -\frac n2\log\frac{1-\ev{1}}{1-\ev{1}-\delta}. \label{eq:endpoint-error}
\end{align}
In the last step \eqref{eq:endpoint-error}, we used the fact that the observation \(V_1[\ev{1}]\) can be obtained in distribution by scaling
\(V_1[\ev{1}+\delta]\) by \(\sqrt{\ev{1}/(\ev{1}+\delta)}\) and adding an
independent Gaussian with variance \(1-\ev{1}/(\ev{1}+\delta)\) per coordinate.
By the data processing inequality we have \(I(\X_2;V_1[\ev{1}])\le I(\X_2;V_1[\ev{1}+\delta])\). Applying the identity,
\[
 I(\X_2;V_1[\eta])=h(V_1[\eta])-h(Z)-\frac n2\log(1-\eta)
\]
we obtain the bound $h(V_1[\ev{1}+\delta])-h(V_1[\ev{1}]) \ge -\frac n2\log\frac{1-\ev{1}}{1-\ev{1}-\delta}$ that produces \eqref{eq:endpoint-error}. Applying the bound \eqref{eq:endpoint-error} to \eqref{eq:sumfirst} we have,
\begin{align}
 \sum_{k=1}^m\big[h(\cyk\mid T_k)-h(Z)\big]
 &\ge\frac{\rhoY}{\ev{1}}\left[
 h\left(V_1\!\left[\ev{1}\right]\right)
 -h\left(Z\right)\right]-\frac{n\rhoY}{2\ev{1}}\log\frac{1-\ev{1}}{1-\ev{1}-(\ev{1}+\rhoY)/m}\\
 &=\frac{\rhoY}{\ev{1}}\left[h(\V_1)-h(Z)\right]-nO(1/m)\label{eq:sumfirstnew}
\end{align}
where we used the facts that $h(V_1[\ev{1}])=h(\V_1)$ and $\frac{\rhoY}{2\ev{1}}\log\frac{1-\ev{1}}{1-\ev{1}-(\ev{1}+\rhoY)/m}=O(1/m)$. 
Now combining~\eqref{eq:sumfirstnew} and~\eqref{eq:sumsecond} we obtain the bound,
\begin{equation}\label{eq:receiver}
 h(\V_2)-h(\Y_1)
 \ge \frac{\rhoV}{\ev{2}}\big[h(Z)-h(\V_2)\big]
     -\frac{\rhoY}{\ev{1}}\big[h(Z)-h(\V_1)\big]
     -nO(1/m).
\end{equation}
Let us rename our parameters $(\rhoV,\rhoY)\rightarrow (\rho_{V,1},\rho_{Y,1})$,  as they correspond to the $\V_2\rightarrow\Y_1$ path, so that we can symmetrically denote the corresponding parameters in the $\V_1\rightarrow\Y_2$ path as $\rho_{V,2},\rho_{Y,2}$.
Adding~\eqref{eq:receiver} and its counterpart with the users exchanged, combined with  \eqref{eq:pair},  we obtain,
\begin{align}
n\RT-\sum_{i=1}^2 I(X_i;Y_i)
 \ge \frac{\rho_{V,1}-\rho_{Y,2}}{\ev{2}}\big[h(Z)-h(\V_2)\big]
     +\frac{\rho_{V,2}-\rho_{Y,1}}{\ev{1}}\big[h(Z)-h(\V_1)\big]-nO(1/m).
\end{align}
Since the bound holds for all sufficiently large \(m\), we let \(m\) grow
arbitrarily large in this bound and obtain
\begin{equation}\label{eq:both-users}
 n\RT-\sum_{i=1}^2 I(X_i;Y_i)
 \ge \frac{\rho_{V,1}-\rho_{Y,2}}{\ev{2}}\big[h(Z)-h(\V_2)\big]
     +\frac{\rho_{V,2}-\rho_{Y,1}}{\ev{1}}\big[h(Z)-h(\V_1)\big].
\end{equation}
Now, since \(\E\|\V_i\|^2=n\), and Gaussians maximize entropy for a given second moment, we have \(h(Z)-h(\V_i)\ge0\). 

Finally, let us verify the signs of the coefficients $\rho_{V,1}-\rho_{Y,2}$ and $\rho_{V,2}-\rho_{Y,1}$, using~\eqref{eq:fixed}. From~ \eqref{eq:defrhoV}, \eqref{eq:matrix}, and \(\ey{2}{1}=(1-\ey{2}{2})\ev{2}\) we obtain
\begin{equation}\label{eq:fractions}
 \begin{aligned}
 \frac{\rho_{V,1}}{\ev{2}+\rho_{V,1}}
 &=1-\frac{\ev{2}}{\ey{1}{1}}
 =\frac{1-h_{21}^2B_1}{B_2}=\frac{1-u_1^2/B_1}{B_2},\\
 \frac{\rho_{Y,2}}{\ev{2}+\rho_{Y,2}}
 &=\frac{\ev{1}\ey{2}{1}}
         {\ev{2}(\ey{2}{2}-\ev{1})+\ev{1}\ey{2}{1}}\\
 &=\frac{\ev{1}(1-\ey{2}{2})}{\ey{2}{2}(1-\ev{1})}
 =h_{12}^2B_2=\frac{u_2^2}{B_2}.
 \end{aligned}
\end{equation}
Since \(\ev{2}>0\), the two fractions on the left have the same ordering as their
numerators. Thus
\begin{equation}\label{eq:ordering}
 \rho_{V,1}\ge\rho_{Y,2}
 \quad\Longleftrightarrow\quad \frac{1-u_1^2/B_1}{B_2}\ge\frac{u_2^2}{B_2}
 \quad\Longleftrightarrow\quad \frac{u_1^2}{B_1}+u_2^2\le1.
\end{equation}
Similarly, \(\rho_{V,2}\ge\rho_{Y,1}\) if and only if \(u_1^2+u_2^2/B_2\le1\).
Thus~\eqref{eq:fixed} gives \(\sum_{i=1}^2 I(X_i;Y_i)\le n\RT\).

Substituting \(\sum_{i=1}^2 I(X_i;Y_i)\le n\RT\) into~\eqref{eq:fano}
and letting \(n\to\infty\) with \(P_e\to0\) gives \(C_\Sigma\le\RT\), completing the proof of our desired converse.\hfill\IEEEQED

\section{One-shot converse bound}\label{sec:oneshot}
Some of the key elements of the preceding proof can be seen clearly by attempting to transform $\V_2$ into $\Y_1$ in a single step, without spreading either observation over $m$ rows. This simpler argument already identifies condition~\eqref{eq:fixed}, but leaves a gap in the resulting sum-rate bound.

\subsection{One-shot completion}
Use the same weights as in~\eqref{eq:defrhoV} and~\eqref{eq:matrix}, writing $(\rhoV,\rhoY)=(\rho_{V,1},\rho_{Y,1})$ for the $\V_2\to\Y_1$ comparison. The one-shot auxiliaries are
\begin{align}
 C_V&=\sqrt{\rhoV}\,\X_1+\sqrt{\ey{1}{2}+\rhoY}\,\X_2+N_{C_V},\\
 C_Y&=\sqrt{\rhoY}\,\X_2+N_{C_Y}.
\end{align}
Choose the noises by joint normalization, as in Section~\ref{sec:rotation}. The same rotation~\eqref{eq:rotation}, with $m=1$, maps $[\V_2;C_V]$ into $[\Y_1;C_Y]$. Rather than using the sufficient trace test~\eqref{eq:mlarge}, we may check feasibility directly. The noise covariance of $[\Y_1;C_Y]$ per channel use is
\[
 \begin{pmatrix}
 1-\ey{1}{1}-\ey{1}{2}&-\sqrt{\ey{1}{2}\rhoY}\\
 -\sqrt{\ey{1}{2}\rhoY}&1-\rhoY
 \end{pmatrix}.
\]
Its positive definiteness is equivalent to
\begin{equation}\label{eq:one-feasible}
 \rhoY<\frac{1-\ey{1}{1}-\ey{1}{2}}{1-\ey{1}{1}}=\frac1{B_1}.
\end{equation}
Using~\eqref{eq:matrix} gives $\rhoY=h_{21}^2h_{12}^2P_2/(1-h_{21}^2B_1)$, so~\eqref{eq:one-feasible} is equivalent to $u_1<1$, which follows from~\eqref{eq:fixed} for nonzero cross-gains. Thus the one-shot completion is feasible throughout the region of Theorem~\ref{th:fixed}. By rotation and the chain rule,
\begin{equation}\label{eq:one-identity}
 h(\Y_1)-h(\V_2)=h(C_V\mid\V_2)-h(C_Y\mid\Y_1).
\end{equation}

\subsection{Bounding the conditional entropies}

For the Y-side, conditioning on $\X_1$ and combining the two
jointly normalized observations of $\X_2$, as in
Section~\ref{sec:conditional}, yields
\begin{equation}\label{eq:one-y}
\begin{aligned}
 h(C_Y\mid\Y_1)-h(Z)
 &\ge h(C_Y\mid\V_1)-h(Z)\\
 &=h(V_1[\ev{1}+\rhoY])-h(\V_1).
\end{aligned}
\end{equation}

For the V-side, the bound is a bit simpler (tangent argument is not needed) in the one-shot setting. Since $\X_1$ and $\X_2$ are conditionally independent
given $\V_2$, we have $I(\X_1;C_V\mid\V_2)
 \le I(\X_1;C_V,\X_2\mid\V_2)  = I(\X_1;C_V\mid\V_2,\X_2)$.
Expanding the mutual information terms and rearranging,
we obtain
\begin{equation}\label{eq:one-cooperation}
\begin{aligned}
 h(C_V\mid\V_2)
 &\le h(C_V\mid\V_2,\X_2)
      +h(C_V\mid\V_2,\X_1)-h(C_V\mid\V_2,\X_1,\X_2).
\end{aligned}
\end{equation}
The terms on the RHS are straightforward to simplify as,
\begin{align}
 &h(C_V\mid\V_2,\X_2)-h(Z)=
 h\left(V_2\left[
 \ev{2}+\frac{\rhoV}{1-\ey{1}{2}-\rhoY}
 \right]\right)-h(\V_2)+\frac n2\log(1-\ey{1}{2}-\rhoY)\\
 &h(C_V\mid\V_2,\X_1)-h(Z)\le
 \frac n2\log\left(1-\frac{\rhoV}{1-\ev{2}}\right)\\
 &h(C_V\mid\V_2,\X_1,\X_2)-h(Z)=
 \frac n2\log\left(
 1-\ey{1}{2}-\rhoY-\frac{\rhoV}{1-\ev{2}}
 \right).
\end{align}

Combined with the monotonicity of $h(V_2[\eta])$
(Lemma~\ref{lem:concave}), specifically,
\[
 h\left(V_2\left[
 \ev{2}+\frac{\rhoV}{1-\ey{1}{2}-\rhoY}
 \right]\right)
 \le h(V_2[\ev{2}+\rhoV]),
\]
we obtain
\begin{align}
 &h(C_V\mid\V_2)-h(Z)\le
 h(V_2[\ev{2}+\rhoV])-h(\V_2)
 +n\epsilon_1,\label{eq:one-v}
\end{align}
where
\begin{equation}\label{eq:one-epsilon}
 \epsilon_1=\frac12\log\left(
 1+\frac{\rhoV(\ey{1}{2}+\rhoY)}
 {(1-\ev{2})(1-\ey{1}{2}-\rhoY)-\rhoV}
 \right).
\end{equation}
The correction $\epsilon_1$ is in nats per channel use,
with positive denominator by feasibility of the
completion. Note that the numerator of the fraction
inside the logarithm is precisely the product of
the signal weights of $\X_1$ and $\X_2$ in $C_V$.

\subsection{Sum-rate bound and motivation for the incremental approach}

Apply the same argument to the $\V_1\to\Y_2$ comparison,
with weights $\rho_{V,2},\rho_{Y,2}$ and correction $\epsilon_2$.
Adding the two copies of~\eqref{eq:one-identity},
using~\eqref{eq:one-y} and~\eqref{eq:one-v}, yields
\begin{align}
 &h(\Y_1)+h(\Y_2)-h(\V_1)-h(\V_2)\notag\\
 &\quad\le h(V_2[\ev{2}+\rho_{V,1}])
 -h(V_2[\ev{2}+\rho_{Y,2}])+h(V_1[\ev{1}+\rho_{V,2}])
 -h(V_1[\ev{1}+\rho_{Y,1}])+n(\epsilon_1+\epsilon_2).
\end{align}
By~\eqref{eq:ordering} and its symmetric counterpart,
both entropy differences are nonpositive under~\eqref{eq:fixed}.
Hence~\eqref{eq:pair} and Fano's inequality give the one-shot bound
\begin{equation}\label{eq:one-cap}
 \RT\le C_\Sigma\le\RT+\epsilon_1+\epsilon_2.
\end{equation}
Evidently, the one-shot calculation leaves us with the gap $\epsilon_1+\epsilon_2$, which remains to be tightened.

The expression for $\epsilon_1$ in~\eqref{eq:one-epsilon}
provides the motivation for splitting the transformation
into $m$ steps. The key observation is that the numerator of
the fraction inside the logarithm in \eqref{eq:one-epsilon} is the product of the two
signal weights in $C_V$. In the $m$-step approach, the corresponding
signal weights in $\cvk$ become $\rhoV/m$ and
$(\ey{1}{2}+\rhoY)/m$. The $k^{th}$ step then has the gap terms $\epsilon_{1,k}=O(1/m^2)$ uniformly over $k=1,\ldots,m$. Accumulated over the $m$ steps, the net gap
$\sum_{k=1}^m\epsilon_{1,k}=O(1/m)\longrightarrow 0.$
An analogous argument applies to the $\V_1\to\Y_2$ comparison. Thus the $m$-step construction tightens the one-shot bound to $\RT$.


\section{Conclusion}\label{sec:conclusion}
The sufficient condition for optimality of TIN  is expanded from the previous triangle condition to a quarter disk condition in Theorem \ref{th:disk} and beyond the $(u_1,u_2)$ parameter space in Theorem \ref{th:fixed}. Remarkable features of the new converse include the use of an expanded observation space to compare the differential entropies of two related signals, such as \(\V_2\) and \(\Y_1\). We distribute each of \(\V_2\) and \(\Y_1\) across several rows and pass from one to the other by changing one row at a time. At each step, we append an auxiliary row so that an orthogonal rotation maps the augmented tuple to the next augmented tuple. The rotation preserves joint differential entropy, so the chain rule expresses the desired change in the entropy as a difference of conditional entropies of the auxiliaries, in a manner analogous to complementary counting. The auxiliaries make these conditional entropies tractable, and summing over the path cancels the intermediate tuple entropies. 

While our auxiliaries are different from genies in terms of how they are used in the converse, it may be insightful to understand if they can also serve as genies in an alternative tight converse. Recall that it is desirable for genies in TIN-optimality converses to be \emph{smart} and \emph{useful} \cite{av}. Consider our one-shot converse  from Section  \ref{sec:oneshot}, where we have the auxiliary $C_Y$ associated with $\Y_1$. Hypothetically, suppose $C_Y$ were provided as a genie observation to Rx-1, in addition to its own observation $\Y_1$. Under Gaussian signaling, $C_Y$ is independent of $(\X_1,\Y_1)$ because $C_Y$ has no $\X_1$ component,  and $C_Y$ is uncorrelated with $\Y_1$ by joint normalization. Thus, $I(\X_1;C_Y\mid \Y_1)=0$ under Gaussian signaling. If used as a genie, $C_Y$ would be a smart genie. What remains to be understood is the \emph{useful} property. Would our $Y$-side auxiliaries also serve as {useful} genies? In other words, would Gaussian signaling with TIN achieve the sum-capacity of the genie-aided channel? 

Last but not least, experiments with AI tools \cite{TanJafar2026Beyond} suggest that the converse can be strengthened to further enlarge the TIN optimality region. However, finding a clean form for it remains a challenge for future work. As a clear target for further progress, it appears a worthy \emph{conjecture} to resolve next would be: $C_\Sigma=\RT\iff \Delta(P,h)\leq 0$.

\appendices

\section{Preliminaries and Proofs}\label{app:prelim}
\subsection{Concavity and monotonicity}
\begin{lemma}\label{lem:concave}
Let \(\X\in\mathbb R^n\) satisfy \(\E\|\X\|^2\le n\), and let
\(Z\sim\mathcal N(0,I_n)\) be independent of \(\X\). Define
\[
 U_\eta=\sqrt{\eta}\,\X+\sqrt{1-\eta}\,Z,\qquad 0\le\eta<1.
\]
Then \(h(U_\eta)\) is concave and nonincreasing in \(\eta\) on \([0,1)\).
\end{lemma}

\begin{IEEEproof}
The corresponding result for scalar
inputs is proved in \cite{cheng-geng}. For the vector case used here,
we apply Costa's entropy power inequality~\cite{costa-epi}.
Let \(N(W)=(2\pi e)^{-1}\exp(2h(W)/n)\). By Costa's entropy power
inequality~\cite{costa-epi}, \(F(s)=N(\X+\sqrt{s}\,Z)\) is concave
for \(s>0\). Entropy-power scaling gives
\[
 N(U_\eta)=\eta F\!\left(\frac{1-\eta}{\eta}\right),
 \qquad 0<\eta<1.
\]
Let \(\eta=(1-\lambda)\eta_0+\lambda\eta_1\), where
\(0<\eta_0,\eta_1<1\) and \(0\le\lambda\le1\). Then
\((1-\eta)/\eta\) is the weighted average of
\((1-\eta_0)/\eta_0\) and \((1-\eta_1)/\eta_1\), with weights
\((1-\lambda)\eta_0/\eta\) and \(\lambda\eta_1/\eta\).
Applying concavity of \(F\) with these weights and multiplying by
\(\eta\) gives
\[
 N(U_\eta)\ge (1-\lambda)N(U_{\eta_0})+\lambda N(U_{\eta_1}).
\]
Since the logarithm is increasing and concave, \(h(U_\eta)\) is
concave on \((0,1)\).

For a chord with endpoint zero, use
\(U_{\lambda\eta}\overset{\mathrm d}{=}
\sqrt{\lambda}\,U_\eta+\sqrt{1-\lambda}\,Z'\), where \(Z'\) is
an independent standard Gaussian vector. The ordinary entropy power
inequality and concavity of the logarithm give
\[
 h(U_{\lambda\eta})\ge (1-\lambda)h(U_0)+\lambda h(U_\eta).
\]
Finally, \(\E\|U_\eta\|^2\le n\), so Gaussian maximum entropy gives
\(h(U_\eta)\le h(U_0)\). Concavity and the maximum at the left
endpoint imply that \(h(U_\eta)\) is nonincreasing.
\end{IEEEproof}

\subsection{Conditional entropy with two inputs}
\begin{lemma}[Conditional entropy upper bound]\label{lem:tangent}
Let \(\X_1,\X_2\) be independent zero-mean inputs with \(\E\|\X_i\|^2=n\).
Suppose
\begin{equation}\label{eq:lemma-pair}
 U_\eta=\sqrt{\eta}\,\X_1+\sqrt{1-\eta}\,Z,\qquad
 C=\sqrt c\,\X_1+\sqrt w\,\X_2+N_C
\end{equation}
are jointly normalized, where \(0<\eta<1\) and \(c,w\ge0\). The noises
\(Z,N_C\) are jointly zero-mean Gaussian and independent of the inputs, \(Z\)
is standard Gaussian, and their joint covariance is nonsingular. Then
\begin{equation}\label{eq:tangent}
 h(C\given U_\eta)-h(Z)
 \le c\,\frac{\mathrm d}{\mathrm d\eta}h(U_\eta).
\end{equation}
\end{lemma}
\begin{IEEEproof}
Under the reference inputs, both rows have covariance \(I_n\) and their
cross-covariance is zero. Subtracting the signal covariance gives
\(\operatorname{Cov}(N_C)=(1-c-w)I_n\) and
\(\operatorname{Cov}(N_C,\sqrt{1-\eta}\,Z)=-\sqrt{\eta c}\,I_n\).
Hence
\begin{equation}\label{eq:noise-representation}
 N_C=-\sqrt{\frac{\eta c}{1-\eta}}\,Z
      +\sqrt{1-w-\frac{c}{1-\eta}}\,Z',
\end{equation}
where \(Z'\) is standard Gaussian and independent of \((Z,\X_1,\X_2)\).
Nonsingularity ensures that the residual variance \(1-w-c/(1-\eta)\) is positive.

Given \(U_\eta\), the translation
\begin{equation}\label{eq:translate}
 C+\frac{\sqrt{\eta c}}{1-\eta}\,U_\eta
 =\frac{\sqrt c}{1-\eta}\,\X_1+\sqrt w\,\X_2
     +\sqrt{1-w-\frac{c}{1-\eta}}\,Z'
\end{equation}
cancels \(Z\) without changing the conditional entropy or the estimation error. The last two terms are independent of each other and of \((\X_1,U_\eta)\).
Subtracting the conditional mean therefore gives
\begin{equation}\label{eq:error}
 \begin{aligned}
 \frac1n\E\|C-\E[C\given U_\eta]\|^2
 &=\frac{c}{(1-\eta)^2}\frac1n\E\|\X_1-\E[\X_1\given U_\eta]\|^2
    +w+1-w-\frac{c}{1-\eta}\\
 &=1+\frac{c}{(1-\eta)^2}
    \left[\frac1n\E\|\X_1-\E[\X_1\given U_\eta]\|^2-(1-\eta)\right].
 \end{aligned}
\end{equation}
Since \(h(C\given U_\eta)=h(C-\E[C\given U_\eta]\given U_\eta)\), Gaussian maximum entropy and \(\log v\le v-1\) give
\begin{equation}\label{eq:estimate}
 h(C\given U_\eta)-h(Z)
 \le h(C-\E[C\given U_\eta])-h(Z)
 \le \frac n2\big[n^{-1}\E\|C-\E[C\given U_\eta]\|^2-1\big].
\end{equation}

Set \(\gamma=\eta/(1-\eta)\). Rescaling \(U_\eta\) to
\(U_\eta/\sqrt{1-\eta}=\sqrt\gamma\,\X_1+Z\) leaves the conditional mean
estimate of \(\X_1\) unchanged. By the vector identity relating mutual information
to minimum mean-square error (I--MMSE)~\cite[Th.~2]{gsv},
the derivative of \(I(\X_1;\sqrt\gamma\,\X_1+Z)\) with respect to \(\gamma\)
is \(\tfrac12\E\|\X_1-\E[\X_1\given U_\eta]\|^2\).
Differentiating \(h(U_\eta)=h(Z)+(n/2)\log(1-\eta)+I(\X_1;U_\eta)\)
and using \(\mathrm d\gamma/\mathrm d\eta=(1-\eta)^{-2}\) gives
\begin{equation}\label{eq:derivative}
 \frac{\mathrm d}{\mathrm d\eta}h(U_\eta)
 =\frac{n}{2(1-\eta)^2}\big[n^{-1}\E\|\X_1-\E[\X_1\given U_\eta]\|^2-(1-\eta)\big].
\end{equation}
Combining this identity with~\eqref{eq:error} and~\eqref{eq:estimate}
gives~\eqref{eq:tangent}.
\end{IEEEproof}

\section{Necessity for Universal Optimality}\label{app:td}
In time division, user \(i\) transmits alone at power \(P_1+P_2\) for a fraction
\(P_i/(P_1+P_2)\) of the time. This meets both power constraints with equality
and achieves \(\RD=\half\log(1+P_1+P_2)\). Expanding gives
\begin{equation}\label{eq:td}
\begin{aligned}
 e^{2\RD}-e^{2\RT}
 &=\frac{(1+P_1+P_2)B_1B_2-(P_1+B_1)(P_2+B_2)}{B_1B_2}\\
 &=\frac{P_1B_2(B_1-1)+P_2B_1(B_2-1)-P_1P_2}{B_1B_2}\\
 &=\frac{P_1P_2}{B_1B_2}
      \left(\frac{u_1^2}{B_1}+\frac{u_2^2}{B_2}-1\right).
\end{aligned}
\end{equation}
For nonzero cross gains,~\eqref{eq:td} gives the same test as the comparison of
full spreading and frequency division in~\cite[Th.~2]{shen}.
For symmetric channels, \(\RT\ge\RD\) reduces to \(u^2\le B/2\),
the necessary condition in~\cite[Sec.~V-B, (31)]{av}.

Fix \(u_1,u_2\ge0\) with \(u_1^2+u_2^2>1\). If both amplitudes are positive, choose
\(1<b<u_1^2+u_2^2\) and set
\begin{equation}\label{eq:compatible-family}
 |h_{21}|=u_1/b,\qquad |h_{12}|=u_2/b,\qquad
 P_1=(b-1)/h_{21}^2,\qquad P_2=(b-1)/h_{12}^2.
\end{equation}
Then \(B_1=B_2=b\), so the channel has the prescribed amplitudes.
Since \((u_1^2+u_2^2)/b>1\),~\eqref{eq:td} gives \(\RD>\RT\).
If \(u_2=0\) and \(u_1>1\), take \(h_{12}=0\), \(|h_{21}|=u_1\), and any \(P_1,P_2>0\).
Now \(B_1=1\), so the term in parentheses in~\eqref{eq:td} is \(u_1^2-1>0\).
Exchanging the users covers \(u_1=0\) and \(u_2>1\).
This proves Theorem~\ref{th:disk}.\hfill\IEEEQED

For each pair outside the disk with \(0<u_1,u_2<1\), increasing \(b\) while keeping
the amplitudes fixed yields a channel on which Gaussian TIN is optimal.
Indeed, Theorem~\ref{th:fixed} gives
\begin{equation}\label{eq:large-b}
 b\ge\max\left\{\frac{u_1^2}{1-u_2^2},\frac{u_2^2}{1-u_1^2}\right\}
 \quad\Longrightarrow\quad C_\Sigma=\RT.
\end{equation}

Finally, for any fixed channel with \(h_{12}h_{21}\ne0\),
\begin{equation}\label{eq:strict-necessary}
 \RT=C_\Sigma\quad\Longrightarrow\quad \RT>\RD
 \quad\Longleftrightarrow\quad
 \frac{u_1^2}{B_1}+\frac{u_2^2}{B_2}<1.
\end{equation}
The equivalence follows from~\eqref{eq:td}.
To rule out equality in general, suppose \(\RT=\RD\) and write
\(\RT(s),\RD(s)\) for the rates at powers
\(sP_1,sP_2\) with fixed gains. Indeed,
\begin{equation}\label{eq:scaled}
 \frac{u_1^2}{B_1}+\frac{u_2^2}{B_2}
 =h_{21}^2(1+h_{12}^2P_2)+h_{12}^2(1+h_{21}^2P_1).
\end{equation}
At powers \(sP_1,sP_2\), the term in parentheses in~\eqref{eq:td}
is affine in \(s\) and vanishes at \(s=1\). It therefore equals
\((s-1)h_{12}^2h_{21}^2(P_1+P_2)\).
Differentiating~\eqref{eq:td} at \(s=1\) gives
\begin{equation}\label{eq:slopes}
 \left.2e^{2\RT}
 \left(\frac{\mathrm d\RD(s)}{\mathrm ds}-\frac{\mathrm d\RT(s)}{\mathrm ds}\right)
 \right|_{s=1}
 =\frac{P_1P_2}{B_1B_2}h_{12}^2h_{21}^2(P_1+P_2)>0.
\end{equation}
Thus the derivative at \(\epsilon=0\) of the time-sharing sum rate
\(\half[\RT(1-\epsilon)+\RD(1+\epsilon)]\) is strictly positive. For
sufficiently small \(\epsilon>0\), use Gaussian TIN for half the time at
powers \((1-\epsilon)P_i\) and time division for half the time with
budgets \((1+\epsilon)P_i\). Each user has average power \(P_i\), and the
sum rate is strictly larger than \(\RT=\RD\).

\section*{ACKNOWLEDGMENT}
GPT-6.2 and GPT-6.3 Astra were used to assist with literature review, proof development, plotting the figures and manuscript editing especially in the Appendix sections.
The authors take full responsibility for the problem formulation, the overall proof strategy, and the correctness of the results.

\bibliographystyle{IEEEtran}
\bibliography{TIN.bib}

\end{document}